\documentclass[11pt,a4paper,twocolumn]{article}
\usepackage[T1]{fontenc}
\usepackage{lmodern,amsmath,amssymb,bm,graphicx,microtype,geometry,xcolor,hyperref,balance}
\definecolor{ink}{HTML}{17344B}
\hypersetup{colorlinks=true,linkcolor=ink,citecolor=ink,urlcolor=ink,pdfauthor={Eugene V. Sukhorukov},pdftitle={Electrical signatures of coherent neutral rotations in the ν=2/3 quantum Hall state}}
\renewcommand{\thesection}{\Roman{section}}

\makeatletter
\renewcommand{\section}{\@startsection{section}{1}{0pt}{-12pt plus -2pt minus -2pt}{8pt}{\centering\normalfont\large\bfseries}}
\renewcommand{\subsection}{\@startsection{subsection}{2}{0pt}{-9pt plus -1pt minus -1pt}{6pt}{\centering\normalfont\normalsize\bfseries}}
\renewcommand{\@seccntformat}[1]{\csname the#1\endcsname.\hspace{.55em}}
\makeatother
\begin{document}
\lefthyphenmin=2\righthyphenmin=3\relax
\raggedbottom
\setlength{\abovedisplayskip}{5.5pt plus 2pt minus 1pt}
\setlength{\belowdisplayskip}{5.5pt plus 2pt minus 1pt}
\setlength{\abovedisplayshortskip}{3pt plus 1pt}
\setlength{\belowdisplayshortskip}{4pt plus 1pt}
\twocolumn[{%
\centering
{\LARGE\bfseries Electrical signatures of coherent neutral rotations\par
in the $\nu=2/3$ quantum Hall state\par}
\vspace{6pt}
{\large Eugene~V.~Sukhorukov\par}
\vspace{2pt}
{\small\itshape Department of Physics, University of Geneva, CH-1211 Geneva, Switzerland\par}
{\small\href{mailto:Eugene.Sukhorukov@unige.ch}{Eugene.Sukhorukov@unige.ch}\par}
\vspace{6pt}
\begin{minipage}{.96\textwidth}
\small
\centerline{\textbf{Abstract}}
\vspace{5pt}
\noindent
At filling $\nu=2/3$, the two leading charge-$e/3$ quasiparticles differ by an electron transfer between the constituent edge channels and form a neutral $SU(2)$ doublet for separated charge and neutral modes. We investigate how coherent transformations of this doublet can be detected through mean electric currents. We consider weak tunneling between edges initially in equilibrium with their respective reservoirs. When two quantum point contacts link three independent edges, the detector currents depend on the overlap of the quasiparticle superpositions favored by the contacts after neutral propagation. Changing the order of phase accumulation and mixing can even reverse the upstream current at fixed source bias. Adding a third contact makes the complex charge-$e/3$ interference harmonic proportional, to cubic order in the tunneling amplitudes, to the trace of an ordered product of tunneling and neutral rotation matrices. For suitable contacts, interchanging two noncommuting rotations changes the interference fringe while leaving the currents unchanged for any choice of two active contacts. Two independently controlled relative phases can produce isolated zeros of the harmonic with opposite phase windings. For separated modes and static rotations, the complex cubic harmonics at the two drains are proportional throughout the phase scan and have the same zeros, provided both response coefficients are fixed and nonzero. This holds for arbitrary flight times. When two of the three contacts have polarization-independent tunneling weights, a symmetry of the model retaining the $e/3$ doublet and $2e/3$ singlet also suppresses every odd harmonic at a zero. A two-contact Fabry--P\'erot interferometer probes the rotations in second order. Here interchanging two rotations can reverse both windings while preserving the fringe magnitude. We establish the conditions for the occurrence and stability of the zeros and propose measurements of their winding.
\end{minipage}
\par
\vspace{8.375pt}
}]

\section{Introduction}
\label{sec:introduction}
Upstream neutral modes at fractional quantum Hall edges carry energy in the direction opposite to the electric current, without carrying net charge themselves. Their presence has been detected through charge noise~\cite{Bid2010,Kumar}. At filling $\nu=2/3$, Gurman \textit{et al.}~\cite{Gurman2012} observed a thermoelectric current through a quantum dot when an upstream neutral mode heated one of its leads. Neutral excitations can also suppress interference~\cite{GoldsteinGefen2016}. Likewise, in electronic interferometers the separation of propagating modes and nonequilibrium noise lead to characteristic patterns of dephasing~\cite{lev_dephasing,LevkivskyiNoise2009,Helzel2015}. In this work we explore a rather different possibility. Can neutral excitations be manipulated coherently, and can the result of a sequence of such manipulations be read out by measuring the mean electric current?

The quantum Hall state at filling $\nu=2/3$ is particularly interesting in this respect. In the minimal spin-polarized edge model, two kinds of quasiparticle of charge $e/3$ produce identical downstream charge pulses, but upstream neutral pulses of opposite sign when the charge and neutral modes are separated. Transferring an electron between the two constituent edge channels converts one such quasiparticle into the other without changing its total charge. They belong to the same Abelian topological sector and form a doublet under neutral $SU(2)$ rotations~\cite{KFP,Takei}. The effects of such rotations on transport have been studied theoretically~\cite{RosenowHalperin2010,Takei,Protopopov2017}, and measurements on a composite edge support the existence of a coherent regime~\cite{Hashisaka2023}. This suggests a way to manipulate the doublet in a short device. An electrostatic gate coupled differently to the two constituent channels changes the relative phase of the two components, whereas a region of coherent electron transfer mixes them. The evolution of the doublet is thus analogous to spin precession, although the pseudospin here is unrelated to the physical electron spin.

\begin{figure}[t!]
\centering
\includegraphics[width=\columnwidth]{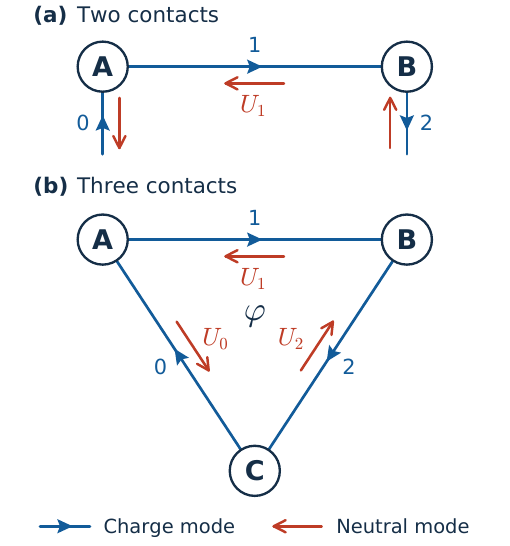}
\caption{Circles denote weak quantum point contacts with tunneling matrices $\Gamma_A$, $\Gamma_B$, and $\Gamma_C$ for the charge-$e/3$ doublet. (a)~$A$ and $B$ couple edges~0 and~2 to a common edge~1~\cite{directional}. (b)~$C$ connects edges~0 and~2, closing the interference path with Aharonov--Bohm phase $\varphi$~\cite{threepath}. Each $U_j$ describes a neutral rotation along edge~$j$ in the direction of the red arrow. All three edges are open. Tunneling arrows and leads to reservoirs are omitted.}
\label{fig:intro_geometries}
\end{figure}

Consider first two weak, spatially separated quantum point contacts (QPCs), shown in Fig.~\ref{fig:intro_geometries}(a). Tunneling from a biased edge at one QPC excites charge and neutral modes on the common edge. The disturbance modifies the rates of tunneling at the other, unbiased QPC, producing an electric current at the remote detector~\cite{directional}. Feldman and Li~\cite{FeldmanLi2008} proposed interchanging the roles of injector and detector in a similar geometry to distinguish candidate quantum Hall states at filling $\nu=5/2$. At $\nu=2/3$, the upstream and downstream responses depend on whether the two contacts favor the same or different quasiparticles of charge $e/3$. We show how the detector current probes the overlap of the quasiparticle combinations selected by the two contacts after coherent neutral propagation between them. Changing the order of mixing and phase accumulation generally changes this overlap and can even reverse the sign of the upstream detector current at fixed source bias. Nevertheless, a rotation matrix $U$ of the doublet and its negative, $-U$, give the same directional response: the measurement does not retain the sign of the coherent amplitudes.

Adding a third weak QPC changes what we can measure [Fig.~\ref{fig:intro_geometries}(b)]~\cite{threepath}. Direct quasiparticle transfer between two edges can now interfere with transfer via the third edge. Let $\Gamma_A$, $\Gamma_B$, and $\Gamma_C$ denote the $2\times2$ matrices of the tunneling amplitudes, in the orientation $0\to1\to2\to0$. Their diagonal elements preserve the quasiparticle label, whereas off-diagonal elements describe conversion during tunneling.

Does biasing one edge favor one member of the doublet? In both geometries of Fig.~\ref{fig:intro_geometries}, each edge is initially in equilibrium with its own reservoir. The voltage applied to the entire edge shifts the energies of the two components equally, since both carry charge $e/3$. The incoming neutral mode thus remains in thermal equilibrium even on the biased edge. A tunneling event can nevertheless excite a particular superposition of the two components. Let $U_j$ denote the neutral rotation along edge~$j$ between its two contacts.

For separated charge and neutral modes and static rotations, we find that the charge-$e/3$ interference contribution, to third order in the QPC tunneling amplitudes, is governed by the complex quantity
\[
 \tau=\operatorname{Tr}\big(\Gamma_C U_2^\dagger
        \Gamma_B U_1^\dagger\Gamma_A U_0^\dagger\big).
\]
Reading the product from right to left, one follows the closed path of tunneling amplitudes in Fig.~\ref{fig:intro_geometries}(b). Since the neutral modes propagate opposite to this direction along each arm, the rotation matrices enter as Hermitian conjugates. Matrix multiplication sums over the intermediate quasiparticle labels, and the trace closes this sum. The corresponding oscillating part of the current at drain $r$ is
\[
 \delta I_r^{(3)}(\varphi)=
    2\operatorname{Re}[\mathcal K_r\tau e^{i\varphi}],
\]
where $\mathcal K_r$ is a complex response coefficient determined by bias, temperature, and flight times, independent of the static neutral rotations. Changes in the modulus and phase of $\tau$ are thus reflected in the amplitude and position of the fringe, at fixed $\mathcal K_r$ and with a common reference for the Aharonov--Bohm phase $\varphi$.

This distinction has a striking consequence. Suppose that two of the QPCs have the same total tunneling weight for any incident superposition of the doublet, although they can still convert one component into the other. In the model retaining the doublet and the neutral-free $2e/3$ quasiparticle, one can then switch off any one of the three QPCs and change the neutral rotations without changing the measured currents, provided the contact tunneling weights, scalar phases, and propagation correlators remain fixed. Yet the same operations with all three contacts active can change the interference fringe. In one example, with rotations about three different pseudospin axes, interchanging two of them makes an absent fringe reappear, even though the currents remain unchanged whenever one contact is switched off. The underlying idea has counterparts in spin-orbit coupled rings~\cite{Avishai2019} and in optics~\cite{Yang2019}. Unlike a proposed interferometric probe of neutral braiding statistics~\cite{HanLeeSim2024}, our scheme detects coherent transformations within an Abelian sector, not a change of quasiparticle exchange statistics.

Another consequence of the matrix structure is revealed by scanning two gate voltages that independently control relative phases of the doublet. The interference fringe may vanish at isolated points in this plane. Its phase is not defined at such a point, but in tracing a closed contour around it the fringe position can advance or retreat by a whole period. Such interference phase singularities are known in optics and mixed-state interferometry~\cite{Bhandari1992,Sjoqvist2000,Bhandari2002}. We establish when the contact selectivity and mixing permit two such zeros with opposite winding numbers. The two drains are related even away from a zero. For separated modes and static rotations, a single rescaling of the amplitude and a constant shift of the fringe position relate the two cubic harmonics throughout the scan, provided both $\mathcal K_r$ are fixed and nonzero. The zeros therefore coincide even for unequal flight times. If two contacts have equal tunneling weights for all incident doublet superpositions, as in the preceding example, a symmetry at the node forces all odd harmonics to vanish in the doublet-plus-singlet model. Sufficiently weak perturbations can shift the zeros without changing their winding numbers, provided the fringe remains nonzero on the enclosing contour.

Does observing the winding require three contacts? Joining edges~0 and~2 of Fig.~\ref{fig:intro_geometries}(a) directly gives a two-contact Fabry--P\'erot interferometer. The amplitudes for tunneling at the two contacts now interfere in second order. In one example, interchanging two neutral rotations leaves the fringe amplitude unchanged at every gate setting. Only by following the phase do we see the difference. As the gate voltages trace the same contour around a zero, the fringe advances by one period in one setting and retreats by one period in the other.

We propose two implementations of the phase controls: placing gates on either side of a region of coherent electron transfer on a single edge, or placing them on different edges to test whether the intervening QPC converts one component into the other. In the three-contact device, the currents measured with one or two contacts active can be compared to the fringe amplitude and phase with all three contacts active. In view of recent observations of coherent quasiparticle bunching~\cite{Ghosh2025}, it is important to identify the charge-$e/3$ contribution. The winding can be detected along a voltage contour where the fringe remains visible, without tuning the device precisely to the zero.

The paper is organized as follows. In Sec.~\ref{sec:edge_model} we introduce the edge model and the coherent control of the doublet. We study the two-contact directional response in Sec.~\ref{sec:directional}, and the three-contact interferometer, including the sensitivity to the order of rotations and the phase singularities, in Sec.~\ref{sec:loop}. Section~\ref{sec:robustness} addresses the robustness of these singularities, Sec.~\ref{sec:experiment} discusses experimental implementations including the two-contact Fabry--P\'erot geometry, and Sec.~\ref{sec:conclusions} concludes the paper. Details of the calculations are given in the Appendices.
\par
\section{Edge model and coherent control}
\label{sec:edge_model}

How can an electrostatic gate change the relative phase of two quasiparticles with the same charge? The two members of the $e/3$ doublet on a $\nu=2/3$ edge differ in how their charge is distributed between the two channels. They therefore acquire different phases under a gate that couples unequally to the channels. Coherent electron transfer between the channels can mix the two components.

\subsection{Charge and neutral modes}
\label{sec:edge_doublet}

We use the minimal spin-polarized edge model with an outer integer channel and an inner, counterpropagating hole channel of filling $-1/3$ \cite{KFP}. We take $x$ to increase downstream. The signed charge densities of the two channels are
\begin{equation}
 \rho_1=\frac{e}{2\pi}\partial_x\phi_1,\qquad
 \rho_2=-\frac{e}{2\pi}\partial_x\phi_2,
 \label{eq:constituent_rho}
\end{equation}
where $e>0$. We introduce the normalized fields
\begin{equation}
 \phi_c=\sqrt{\frac32}\,(\phi_1-\phi_2),\qquad
 \phi_n=\frac{\phi_1-3\phi_2}{\sqrt2}.
 \label{eq:charge_neutral}
\end{equation}
The total density is $\rho=(e/2\pi)\sqrt{2/3}\,\partial_x\phi_c$. A fluctuation of $\phi_n$ changes the two densities by equal and opposite amounts.

For wavelengths long compared with the screening length, we write the edge Hamiltonian as
\begin{align}
 H_0=\frac{\hbar}{4\pi}\int dx\,\big[&
 v_c(\partial_x\phi_c)^2+v_n(\partial_x\phi_n)^2 \notag\\
 &+2u\,\partial_x\phi_c\,\partial_x\phi_n\big],
 \label{eq:H0}
\end{align}
where $v_c,v_n>0$ and $u^2<v_cv_n$. At $u=0$ the charge mode propagates downstream with speed $v_c$ and the neutral mode upstream with speed $v_n$.

This separation occurs at the disorder-dominated fixed point of Kane, Fisher, and Polchinski (KFP) \cite{KFP}. A short interferometer may be too clean to reach this regime. Strong Coulomb interactions can nevertheless lead to nearly the same mode structure \cite{Levkivskyi2009}. If the screening length exceeds the transverse width of the edge, the long-range part of the interaction couples primarily to the total density. The resulting term proportional to $\rho^2$ enhances $v_c$ alone. The propagating modes then approach the charge and neutral fields of Eq.~\eqref{eq:charge_neutral} when
\begin{equation}
 |\beta|\ll1,\qquad \beta=-\frac{2u}{v_c+v_n}.
 \label{eq:residual}
\end{equation}
A large ratio of propagation speeds alone does not establish this condition. It is the small admixture of the total charge in the slow mode that matters for the doublet.

The separation of fast charge and slow neutral modes observed at $\nu=2$ illustrates the Coulomb mechanism for copropagating channels \cite{Bocquillon}. At $\nu=2/3$, noise measurements have revealed upstream neutral transport \cite{Bid2010}, including ballistic propagation \cite{Kumar}. Measurements in a composite $1/3$--$1$ junction also show a coherent--incoherent crossover consistent with the disorder-dominated model \cite{Hashisaka2023}. These observations do not fix $u$ in a given interferometer.

\subsection{The doublet and electron transfer}
\label{sec:local_mixing}

At $u=0$ the two leading quasiparticle fields of charge $e/3$ differ only in their neutral factors. We write the bosonic parts of the annihilation operators as
\begin{equation}
 \Psi_\pm=:\!\exp\left[i\left(
 \frac{\phi_c}{\sqrt6}\pm\frac{\phi_n}{\sqrt2}\right)\right]\!: .
 \label{eq:doublet}
\end{equation}
The downstream and upstream exponents of each correlator are $1/6$ and $1/2$, giving a single-edge scaling dimension $h=1/3$. The charge-$2e/3$ singlet
\begin{equation}
 \Psi_s=:\!\exp(i\sqrt{2/3}\,\phi_c)\!:
 \label{eq:singlet}
\end{equation}
has the same dimension. The relative tunneling amplitudes of these three excitations depend on the contact.

In the original channels, Eq.~\eqref{eq:charge_neutral} gives $\Psi_-=:\!e^{i\phi_2}\!:$ and $\Psi_+=:\!e^{i(\phi_1-2\phi_2)}\!:$. Their adjoints inject charges $(\Delta Q_1,\Delta Q_2)$ given by
\begin{equation}
 \begin{aligned}
 \Psi_-^\dagger &\colon\quad (0,e/3),\\
 \Psi_+^\dagger &\colon\quad (e,-2e/3).
 \end{aligned}
 \label{eq:doublet_charges}
\end{equation}
Moving one electron from the outer to the inner channel changes the charges by $(e,-e)$ and converts the first configuration into the second. The two excitations thus belong to the same Abelian topological sector.

The charge factors cancel in this local process. For coherent transfer on one edge we write
\begin{align}
 H_\perp&=\int dx\,\big[\xi(x)J^+(x)+\xi^*(x)J^-(x)\big],\label{eq:Hperp}\\
 J^+&\propto :\!e^{-i\sqrt2\phi_n}\!:,\qquad J^-=(J^+)^\dagger .
 \label{eq:neutral_tunnel}
\end{align}
Here $\xi(x)$ is a static tunneling amplitude. A localized impurity can supply the momentum needed for transfer between the channels. At $u=0$, $J^\pm$ act as the raising and lowering operators of the neutral $SU(2)$ doublet \cite{KFP}. A differential gate coupled only to the densities shifts the relative phase. Conversion requires a nonzero electron-transfer amplitude.

The coupling $u$ mixes the propagating modes while preserving both channel charges. On a uniform clean edge it splits the scaling dimensions to first order (Appendix~\ref{app:mixing}),
\begin{equation}
 h_\pm=\frac13\pm\frac{\beta}{2\sqrt3}+O(\beta^2).
 \label{eq:splitting}
\end{equation}
Imperfect separation can thus change the relative tunneling weights without converting the components. We take $u=0$ below to describe coherent rotations.

\textit{Neutral pseudospin.}---The two configurations in Eq.~\eqref{eq:doublet_charges} differ by one electron transfer. We can therefore describe their coherent mixing in the language of spin precession. The pseudospin density has components $J^\pm=J^x\pm iJ^y$ given by Eq.~\eqref{eq:neutral_tunnel} and
\begin{equation}
 J^z=-\frac{\rho_1+3\rho_2}{2e}
     =-\frac{\partial_x\phi_n}{2\pi\sqrt2}.
 \label{eq:jz}
\end{equation}
Indeed, $\Psi_\pm^\dagger$ changes $\int dx\,J^z$ by $\pm1/2$. These densities are the $SU(2)_1$ currents of the neutral sector \cite{KFP,Takei}. They act on the neutral factors $g_\pm$ of the annihilation fields in Eq.~\eqref{eq:doublet} as on a spinor (Appendix~\ref{app:spin}).

Let $x$ increase from $0$ at $A$ to $L$ at $B$ and $s=L-x$ from $B$ to $A$, along neutral propagation. A smooth gate couples to the channel densities through $\sum_i\mathcal E_i\rho_i/e$, where $\mathcal E_i$ is the screened energy of a positive charge $e$. By Eq.~\eqref{eq:doublet_charges} the two components differ in energy by $\delta\mathcal E=\mathcal E_1-\mathcal E_2$. Omitting the common charge phase, the Heisenberg equation for $g=(g_+,g_-)^T$ is
\begin{align}
 i\hbar(\partial_t+v_n\partial_s)g&=M(s)g,\notag\\
 M&=\begin{pmatrix}\delta\mathcal E/2&\xi\\
 \xi^*&-\delta\mathcal E/2\end{pmatrix}.
 \label{eq:spinor_transport}
\end{align}
The gate acts as a longitudinal field and electron transfer as a transverse field.

Define the rotation $U$ by $g_A(t)=U g_B(t-L/v_n)$. Along the trajectory $dt=ds/v_n$, so
\begin{equation}
 U=\mathcal T_s\exp\left[-i\int_0^L
 \frac{M(s)}{\hbar v_n}\,ds\right].
 \label{eq:ordered_rotation}
\end{equation}
Later operations stand to the left. Such spatially ordered neutral rotations also describe the effects of disorder in composite edges \cite{RosenowHalperin2010,Protopopov2017}. A gate with $\xi=0$ produces a relative phase,
\begin{equation}
 Z(\alpha)=e^{-i\alpha\sigma_z/2},\qquad
 \alpha=\int_G\frac{\delta\mathcal E}{\hbar v_n}\,ds .
 \label{eq:Zgate}
\end{equation}
We denote by $R$ the same evolution across a region of electron transfer, which we call a mixer. For $\delta\mathcal E=0$ and $\xi=|\xi|e^{i\chi}$ of constant phase,
\begin{align}
 R&=\begin{pmatrix}
 \cos(\vartheta/2)&-ie^{i\chi}\sin(\vartheta/2)\\
 -ie^{-i\chi}\sin(\vartheta/2)&\cos(\vartheta/2)
 \end{pmatrix},\notag\\
 \vartheta&=2\int_R\frac{|\xi|}{\hbar v_n}\,ds .
 \label{eq:Rmix}
\end{align}
For $0<p=|R_{+-}|^2=\sin^2(\vartheta/2)<1$, either component emerges as a coherent superposition. A subsequent gate changes the relative phase of its two amplitudes.

\subsection{Order of the neutral rotations}
\label{sec:operation_order}
\begin{figure}[ht]
 \centering
 \includegraphics[width=.88\columnwidth]{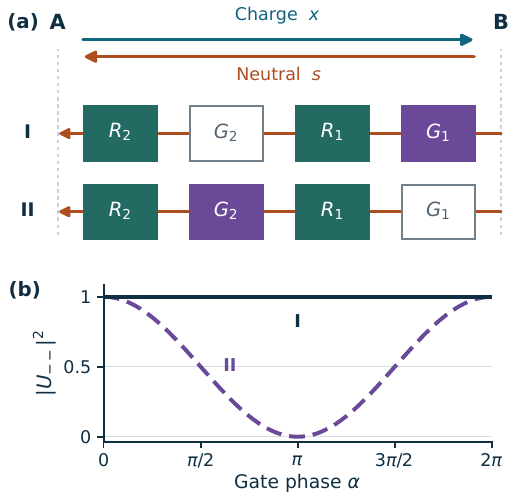}
 \caption{(a)~The neutral mode travels from $B$ to $A$. The shaded gate produces a phase $\alpha$ before (I) or after (II) the first mixer. (b)~Return weight for the $-$ component with $R_2=R_1^\dagger$ and $p=1/2$.}
 \label{fig:edge_order}
\end{figure}
A second mixer recombines the amplitudes. With two independently biased gates we can change the order of phase accumulation and mixing while keeping both mixers fixed [Fig.~\ref{fig:edge_order}(a)]. Applying the same phase at $G_1$ or $G_2$ gives
\begin{align}
 U_{\rm I}&=R_2R_1 Z(\alpha),\notag\\
 U_{\rm II}&=R_2 Z(\alpha)R_1 .
 \label{eq:settings}
\end{align}
Reversing the source bias at fixed magnetic field leaves this order unchanged.

Consider the $-$ component at both ends. It can retain its label at both mixers or change it twice. Only in setting II do the two alternatives acquire opposite phases. For $R_2=R_1^\dagger$ their amplitudes before adding the gate phases are $1-p$ and $p$, where $p$ is the conversion probability of either mixer. Hence
\begin{align}
 |(U_{\rm I})_{--}|^2&=1,\notag\\
 |(U_{\rm II})_{--}|^2&=1-4p(1-p)\sin^2(\alpha/2).
 \label{eq:contrast}
\end{align}
The contrast is maximal at $p=1/2$. Two arbitrary partial mixers also produce oscillations (Sec.~\ref{sec:directional}\,\ref{sec:two_order}).

\textit{Preparation of the edges.}---With tunneling between edges switched off, each edge is in equilibrium with its own macroscopic reservoir at voltage $V_j$ and temperature $T$~\cite{directional,threepath}. Both ends of the edge terminate in this reservoir, which absorbs the outgoing modes and supplies the incoming ones incoherently. The bias is applied between edges. On a given edge both constituent channels share the same electrochemical potential. From Eq.~\eqref{eq:doublet_charges} the voltage shifts the energy of the $-$ component by $eV_j/3$ and that of the $+$ component by $eV_j-2eV_j/3=eV_j/3$.

For separated modes we take the incident charge and neutral fluctuations to be independent. The thermal neutral state has no pseudospin bias and is $SU(2)$ invariant (Appendix~\ref{app:spin}). Its two-point function is therefore proportional to the identity. Propagation from $B$ to $A$ multiplies the two-point function on the left by $U$. For $\Psi=(\Psi_+,\Psi_-)^T$ we obtain
\begin{equation}
 \langle\Psi_A(t)\Psi_B^\dagger(0)\rangle
 =G_c^{AB}(t)\,G_n(t-L/v_n)\,U ,
 \label{eq:endpoint_U}
\end{equation}
where $G_c^{AB}$ and $G_n$ are the charge and incident neutral correlators. We next ask which projection of $U$ the two contacts measure.

\section{Directional readout with two contacts}
\label{sec:directional}
We now bring two edges close together at each QPC, keeping the $\nu=2/3$ fluid connected through the constriction. We consider weak backscattering of quasiparticles across this fluid and neglect interactions between opposite edges in the unperturbed propagators. Tunneling of a doublet quasiparticle excites both charge and neutral modes. The disturbance reaching the second, unbiased QPC changes its tunneling rates~\cite{directional}. The resulting detector current probes the neutral rotation between the contacts.

\begin{figure}[ht]
\centering
\includegraphics[width=\columnwidth]{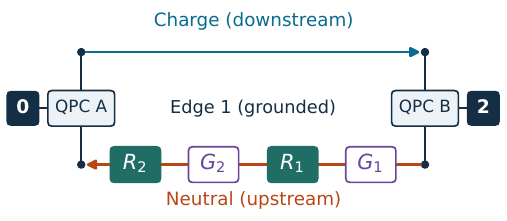}
\caption{Two weak QPCs connect the grounded edge 1 to edges 0 and 2. The gates and mixers are those of Fig.~\ref{fig:edge_order}. For downstream detection, bias 0 and measure at 2. For upstream detection, bias 2 and measure at 0.}
\label{fig:two_arm}
\end{figure}

\subsection{Contact polarizations}
With the common edge grounded [Fig.~\ref{fig:two_arm}], we bias one outer edge and measure the current at the other. We call this the detector current (the remote current of Ref.~\cite{directional}). Exchanging the source and detector at fixed magnetic field gives
\begin{equation}
 I_d=I_2(V,0,0),\qquad I_u=I_0(0,0,V),
 \label{eq:two_currents}
\end{equation}
where $I_b$ is the change in the current collected by reservoir $b$ upon switching on tunneling at fixed reservoir voltages. Positive $I_b$ denotes additional positive charge entering that reservoir. The neutral mode always travels from $B$ to $A$.

For the $q=e/3$ doublet the directed tunneling operators are
\begin{equation}
 T_A=\Psi_1^\dagger\Gamma_A\Psi_0,\qquad
 T_B=\Psi_2^\dagger\Gamma_B\Psi_1,
 \label{eq:two_transfers}
\end{equation}
and the perturbation includes their adjoints. The matrices $\Gamma_A$ and $\Gamma_B$ can differ. Weak backscattering constrains the overall tunneling strength but leaves open which components can tunnel. For example, converting $-$ into $+$ during transfer changes the total charges of the outer and inner channels, summed over both edges, by $(e,-e)$ [Eq.~\eqref{eq:doublet_charges}]. If these charges are separately conserved, the corresponding matrix element vanishes. Coherent electron transfer between the channels of one edge can supply this change. At $u=0$ all allowed local doublet transfers have the same scaling dimension $2/3$ [Eq.~\eqref{eq:qpcsplit}], so their relative amplitudes depend on the microscopic structure of the QPC.

The two-point functions on edges 0 and 2 are proportional to the identity. Contracting the external indices of each pair of transfers, e.g., $\sum_m(\Gamma_A)_{im}(\Gamma_A)^*_{km}=(\Gamma_A\Gamma_A^\dagger)_{ik}$, gives the matrices on the shared edge
\begin{equation}
 \varrho_A=\frac{\Gamma_A\Gamma_A^\dagger}{N_A},\quad
 \varrho_B=\frac{\Gamma_B^\dagger\Gamma_B}{N_B},\quad
 N_j=\operatorname{Tr}(\Gamma_j^\dagger\Gamma_j).
 \label{eq:contact_filters}
\end{equation}
\begin{samepage}
The local doublet current gives $N_j$~\cite{directional}
\begin{align}
 j_j^{(2)}&=\frac{q k_{\rm B}T}{\hbar}P_j
 f_\Delta\left(\frac{q V_j}{k_{\rm B}T}\right),\notag\\
 P_j&=\frac{N_j\tau_0^2}{\hbar^2}
 \left(\frac{k_{\rm B}T\tau_0}{\hbar}\right)^{2\Delta-2}.
 \label{eq:local_strength}
\end{align}
\end{samepage}
Here $V_j$ denotes the directed voltage drop across contact $j=A,B$. The short-time cutoff is $\tau_0$ and $f_\Delta$ is the local scaling function in Ref.~\cite{directional}. Since $\Delta=2h=2/3$, the dimensionless doublet strength scales as $P_j\propto T^{-2/3}$.

The normalized matrices characterize the contact polarizations, $\varrho_j=(\mathbf1+\boldsymbol\eta_j\cdot\boldsymbol\sigma)/2$. A contact selecting a single spinor has $|\boldsymbol\eta_j|=1$, whereas equal eigenvalues give $\boldsymbol\eta_j=0$. Transporting the polarization at $B$ to $A$ [Eq.~\eqref{eq:endpoint_U}] gives the overlap
\begin{align}
 \kappa(U)&=2\,\operatorname{Tr}(\varrho_A U\varrho_B U^\dagger)-1\notag\\
 &=\boldsymbol\eta_A\cdot\mathcal R(U)\boldsymbol\eta_B ,
 \label{eq:transported_overlap}
\end{align}
where $\mathcal R(U)$ is the three-dimensional rotation induced by $U$ through conjugation of the Pauli matrices. If only the $-$ component tunnels at both QPCs, $(1+\kappa)/2=|U_{--}|^2$. Thus even a single tunneling channel at each QPC suffices to detect mixing on the common edge.

A related effect appears in the fourth-order upstream current calculated by Feldman and Li~\cite{FeldmanLi2008} for the disorder-dominated anti-Pfaffian edge. There, electron tunneling at each contact selects a linear combination of three neutral Majorana fields. Static disorder rotates these fields between the contacts and can thereby change the detector current. In our case, the overlap $\kappa$ can be varied at fixed contact polarizations by changing the order of phase accumulation and mixing.

\subsection{How the overlap enters the current}
The unbiased detector carries no mean current when the injector is switched off. To second order in the injector amplitude, tunneling changes the correlations on edge~1. The detector probes this change to second order in its own amplitude. This gives the mixed fourth-order contribution to the detector current~\cite{directional}. Charge neutrality on each outer edge requires a tunneling operator and its adjoint at the corresponding contact. A four-point function on edge~1 connects the two contacts. After the external contractions the current is linear in each matrix of Eq.~\eqref{eq:contact_filters}. The static rotation can be absorbed into $U\varrho_B U^\dagger$, leaving an $SU(2)$-invariant free neutral state in the common basis.

Choose this basis so that $\varrho_A$ is diagonal. Rotations about its polarization axis leave the current and $\varrho_A$ invariant. By linearity we can average $U\varrho_B U^\dagger$ over this angle, retaining its diagonal entries in that basis. This exact symmetry operation preserves the coherent evolution. The weight for equal labels is then $\operatorname{Tr}(\varrho_A U\varrho_B U^\dagger)=(1+\kappa)/2$, and for opposite labels it is $(1-\kappa)/2$. The neutral vertex coefficients of the doublet have mutual product $+1/2$ or $-1/2$, respectively, while the charge product is $1/6$. The remote responses are thus different despite identical local exponents.

Let $\mathcal I_r^{s,o}$ denote the signed dimensionless currents for equal and opposite labels ($r=d,u$). Then~\cite{directional}
\begin{align}
 I_r^{(4)}&=I_* \left[\frac{1+\kappa}{2}\mathcal I_r^s
                +\frac{1-\kappa}{2}\mathcal I_r^o\right],\notag\\
 I_*&=\frac{q k_{\rm B}T}{\hbar}P_AP_B ,
 \label{eq:readout}
\end{align}
\begin{samepage}
The two response functions depend on the scaled bias and relative flight delay,
\begin{equation}
 x=\frac{qV}{k_{\rm B}T},\qquad
 \zeta=\frac{k_{\rm B}T}{\hbar}\left(\frac{L}{v_c}+\frac{L}{v_n}\right).
 \label{eq:scales_pair}
\end{equation}
The flight times add because the two propagation fronts travel in opposite directions.
\end{samepage}

\subsection{Changing the order of phase and mixing}
\label{sec:two_order}
The overlap in Eq.~\eqref{eq:transported_overlap} applies to arbitrary contact polarizations. For example, with $R_2=R_1^\dagger$ the two settings in Fig.~\ref{fig:edge_order} give $U_{\rm I}=Z(\alpha)$ and $U_{\rm II}=R_1^\dagger Z(\alpha)R_1$, rotations by the same angle about different axes when $R_1$ changes the gate axis. The two projections generally oscillate differently, though special orientations can remove the contrast.

For illustration, choose both contact polarizations along the gate axis, $\boldsymbol\eta_j=h_j\hat{\mathbf z}$ with $|h_j|\leq1$. Then $\kappa=h_Ah_B(2|U_{--}|^2-1)$. Even for arbitrary fixed mixers, setting I gives a phase-independent return weight with these polarizations. In setting II,
\begin{equation}
 (U_{\rm II})_{--}=a e^{-i\alpha/2}+b e^{i\alpha/2},
 \label{eq:two_amplitudes}
\end{equation}
where $a=(R_2)_{-+}(R_1)_{+-}$ and $b=(R_2)_{--}(R_1)_{--}$. The two amplitudes describe changing the component twice and preserving it throughout. Their interference gives an oscillation of amplitude $2\sqrt{p_1p_2(1-p_1)(1-p_2)}$ in the return weight, with $p_i=|(R_i)_{+-}|^2$. Partial mixing at both mixers suffices, and their probabilities and phases may differ.

For the inverse pair $R_2=R_1^\dagger$ with common conversion probability $p$, Eq.~\eqref{eq:contrast} gives
\begin{align}
 \kappa_{\rm I}&=h_Ah_B,\notag\\
 \kappa_{\rm II}&=h_Ah_B[1-8p(1-p)\sin^2(\alpha/2)].
 \label{eq:two_order}
\end{align}
At $p=1/2$ the second overlap is $h_Ah_B\cos\alpha$. Partial polarization reduces the contrast, and either unpolarized contact eliminates it.

\begin{figure}[ht]
\centering
\includegraphics[width=\columnwidth]{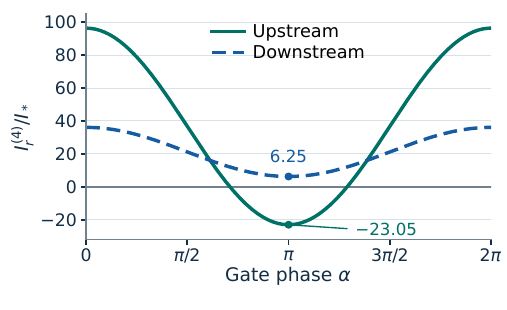}
\caption{Calculated doublet currents in setting II for $h_A=h_B=1$, $p=1/2$, $x=1$, and $\zeta\to0$. Setting I stays at the values at $\alpha=0$.}
\label{fig:two_scan}
\end{figure}

Figure~\ref{fig:two_scan} illustrates the short-flight limit $\zeta,|x|\zeta\ll1$ for distinct contacts. At $x=1$, $\mathcal I_u^s=96.36$ and $\mathcal I_u^o=-23.05$~\cite{directional}. Thus the upstream current changes sign at $\kappa\simeq-0.614$, even though the source bias remains fixed. For balanced mixers, partial filters reach the zero when $|h_Ah_B|$ exceeds about $0.614$.

\begin{samepage}
\textit{Current differences.}---At fixed bias, temperature, contact matrices and scalar correlators, the difference $\delta I_r=I_{r,\rm II}-I_{r,\rm I}$ is
\begin{equation}
 \delta I_r^{(4)}=\frac{I_*}{2}
 (\mathcal I_r^s-\mathcal I_r^o)\delta\kappa .
 \label{eq:two_diff}
\end{equation}
\end{samepage}
Appendix~\ref{app:directional} establishes, for every fixed finite $x$,
\begin{equation}
 \delta I_u^{(4)}=4\,\delta I_d^{(4)}
 \qquad(\zeta\to0).
 \label{eq:four}
\end{equation}
This relation concerns signed current changes on a common calibrated scale. Changes in contact polarization at fixed strengths can also satisfy it. Attributing the signal to the edge rotation requires stable contact matrices. A common static charge phase cancels between conjugate transfers at each contact.

\textit{Finite flight times.}---How does a finite delay affect this test? Both current differences in Eq.~\eqref{eq:two_diff} still contain the same change $\delta\kappa$ in the overlap. As we vary the gate phase $\alpha$ at fixed $x$ and $\zeta$, the points $(\delta I_d^{(4)},\delta I_u^{(4)})$ therefore lie on a straight line through the origin. For nonzero downstream contrast the slope is
\[
 \frac{\mathcal I_u^s-\mathcal I_u^o}
      {\mathcal I_d^s-\mathcal I_d^o}.
\]
The slope approaches four slowly. For equal labels the leading corrections scale as $\zeta^{1/3}$, and the upstream correction is twice the downstream one. For opposite labels the corrections start at order $\zeta^{2/3}$~\cite{directional}. At $x=1$ and $\zeta=0.01$, the full response functions of Ref.~\cite{directional} give a slope of $5.24$.

A finite delay can make the reversal of the upstream current easier to observe. At $x=1$, the zero of $I_u^{(4)}$ moves from $\kappa\simeq-0.614$ in the short-flight limit to $-0.502$ at $\zeta=0.01$. For balanced mixers and $h_Ah_B=0.55$, setting II gives $\kappa=0.55\cos\alpha$ [Eq.~\eqref{eq:two_order}]. Its minimum, $-0.55$, lies between the two thresholds. The upstream current thus stays positive throughout the phase scan in the short-flight limit, but changes sign at $\zeta=0.01$.

In the thermally resolved ballistic limit ($\zeta\gg1$ at fixed $x$), the downstream doublet response becomes independent of $\kappa$:
\begin{equation}
 I_u^{(4)}/I_d^{(4)}\longrightarrow\rho_\infty(x)\kappa,
 \qquad \rho_\infty(1)\simeq3.05 .
 \label{eq:resolved_ratio}
\end{equation}
This ratio assumes doublet transfer alone, a calibrated relative gain and a nonzero downstream reference~\cite{directional}.

\textit{Singlet transfer.}---At fourth order each contact has a pair of opposite transfers of equal charge magnitude. If either pair belongs to the $2e/3$ singlet, only the charge mode links the contacts. Local neutral correlations may remain at the other contact. With local commuting transfers and separated modes, the intercontact retarded commutator vanishes for upstream detection, since the charge disturbance travels downstream. Their downstream terms are independent of $U$ and cancel in the gate difference at fixed strengths and scalar correlators.

Equation~\eqref{eq:readout} contains a single overlap. In particular, $\kappa(U)=\kappa(-U)$ even for pure filters. We next consider the additional information available when a third contact closes the path.

\section{Coherent rotations in a three-path interferometer}
\label{sec:loop}
The directional measurement of Sec.~III probes the projection of a neutral rotation on two contact polarizations. A third weak contact provides a new interference contribution: direct quasiparticle transfer interferes with a two-step transfer through the other two contacts. We show that the ordered product of neutral rotations around this closed path affects the current even when the currents with any one QPC switched off are insensitive to these rotations.

In the proposal of Han, Lee, and Sim~\cite{HanLeeSim2024}, a separate QPC injects quasiparticles whose neutral excitations reach a two-contact Fabry--P\'erot interferometer. Both members of the doublet have the same neutral monodromy. Consequently, in the dilute, high-bias limit, the relative fringe amplitude and phase shift are insensitive to their relative tunneling strengths (see note~61 of Ref.~\cite{HanLeeSim2024}). In our geometry, coherent rotations within this same doublet can extinguish or restore the interference fringe.

\subsection{The complex harmonic of the terminal current}
\label{sec:loop_complex}
\begin{figure}[ht]
\centering
\includegraphics[width=\columnwidth]{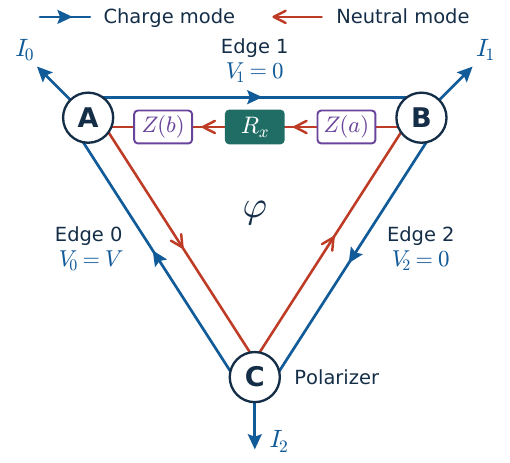}
\caption{Three open edges coupled by QPCs $A$, $B$, and $C$. The positive tunneling orientation is $0\to1\to2\to0$. Both ends of edge~$j$ connect to the same reservoir at $V_j$. Reservoirs 1 and 2 are grounded. Outward arrows define the positive direction of the excess currents $I_j$ collected downstream. Each $I_j$ includes contributions from both contacts on edge~$j$. On edge~1 the neutral mode travels from $B$ to $A$ through phase gate~$a$, the mixer, and phase gate~$b$, in that order. In this example $C$ acts as a polarizer.}
\label{fig:loop_device}
\end{figure}

We connect the two outer edges of Fig.~\ref{fig:two_arm} by a third QPC, $C$, as in the three-path geometry of Ref.~\cite{threepath}. On edge~0, for example, the charge mode travels from reservoir~0 through $C$ and $A$ back to reservoir~0. The incident neutral mode comes from the same reservoir and reaches $A$ first. Interference thus involves a closed sequence of transfers between open edges. There is no isolated island whose charge fluctuates with tunneling. We retain the equilibrium preparation of Sec.~\ref{sec:edge_model}\,\ref{sec:operation_order}, weak tunneling, separated modes and static neutral rotations. Charge is collected downstream. At $V_0=V>0$ and $V_1=V_2=0$ (Fig.~\ref{fig:loop_device}), the third directed transfer, complementing Eq.~\eqref{eq:two_transfers}, is
\begin{equation}
 T_C=\Psi_0^\dagger\Gamma_C\Psi_2 .
 \label{eq:third_contact}
\end{equation}
Here and below the fields at a QPC are evaluated at its two endpoints. Let $\varphi$ denote the controlled Aharonov--Bohm phase of the charge $q=e/3$ loop. Its geometric contribution is $2\pi(q/e)\Phi/\Phi_0$, where $\Phi$ is the enclosed flux and $\Phi_0=h/e$. By charge rephasing we place the controlled phase on link $C$, with fixed contact phases included in the $\Gamma_j$. Each fringe measurement is a phase scan at fixed gate settings and contact matrices; the assignment of $q$ is not inferred from a universal flux period of the complete electronic device.

On edge $j$ denote the upstream and downstream endpoints, relative to the charge propagation direction, by $u$ and $d$. The rotation $U_j$ governs the propagation of the neutral annihilation spinor from $d$ to $u$ [Eq.~\eqref{eq:ordered_rotation}]. For example, $U_1$ describes propagation from $B$ to $A$. The contraction between $\Psi_{j,d}$ and $\Psi_{j,u}^\dagger$ therefore contains $U_j^\dagger$, multiplying the scalar correlator, as follows from Eq.~\eqref{eq:endpoint_U} with the endpoints interchanged.

The leading contribution to the first harmonic is cubic in the QPC amplitudes. Charge neutrality in the expectation value requires one charge-$q$ transfer at each contact, all in the positive orientation, or the three adjoint transfers. There is exactly one annihilation and one creation field on each edge. Since the incoming neutral correlators are proportional to the identity, the spinor contraction of the three directed transfers gives
\begin{equation}
 \tau=\operatorname{Tr}\big(\Gamma_C U_2^\dagger
             \Gamma_B U_1^\dagger\Gamma_A U_0^\dagger\big).
 \label{eq:loop_trace}
\end{equation}
Each factor connects the adjacent spinor indices; for instance the contraction on edge 1 connects the spinor created by $\Gamma_A$ at $A$ to the one annihilated by $\Gamma_B$ at $B$. The two components have the same exponents and, with a consistent vertex convention, the same exchange algebra. Thus every time ordering of the three positive transfers has the same spinor trace. Only their scalar correlations and exchange phases depend on the time ordering (Appendix~\ref{app:loop} and Ref.~\cite{threepath}). The reversed transfers give the complex conjugate of the full harmonic.

We define the complex first harmonic $H_r$ of the terminal current by
\begin{align}
 I_r(\varphi)&=\overline I_r+2\,\operatorname{Re}
       \big[H_r e^{i\varphi}\big]+\cdots ,\notag\\
 H_r^{(3)}&=\mathcal K_r\,\tau .
 \label{eq:loop_harmonic}
\end{align}
Here $\overline I_r$ is the phase-independent current; the dots denote higher harmonics. The first fringe has magnitude $2|H_r|$ and phase $\arg H_r$. Both tunneling contributions adjacent to terminal $r$ must enter $\mathcal K_r$, which depends on bias, temperature and flight times, but not on the static neutral rotations. If the incoming neutral mode on the biased edge were polarized, its two-point function could weight the components differently in the two drain currents. The common factor $\tau$ would then no longer be guaranteed.

For unresolved flight times the scalar coefficients are those of the $e/3$ excitation in Ref.~\cite{threepath}. With $F$ the subtracted time integral in Appendix~\ref{app:loop},
\begin{align}
 \mathcal K_2&=-\frac{iq}{\sqrt3\hbar^3}F,\notag\\
 \mathcal K_1&=-\frac{2iq}{\sqrt3\hbar^3}e^{2\pi i/3}F^*,\qquad
 \mathcal K_0=-\mathcal K_1-\mathcal K_2 .
 \label{eq:loop_scalar}
\end{align}
These obey current conservation and give nonzero scalar coefficients at both drains for positive bias and finite temperature. The short-flight condition is $\max(2\pi k_{\rm B}T,qV)t_{\rm f}/\hbar\ll1$, where $t_{\rm f}$ is the longest participating mode flight time; the contacts must remain distinct. The tunneling amplitudes must be weak at their respective infrared scales, including the thermal scale of the unbiased link. Finite delays change the scalar coefficients but not the trace in Eq.~\eqref{eq:loop_trace} under static neutral transport. In the short-flight limit $|H_1^{(3)}|=2|H_2^{(3)}|$. A zero of $\tau$ eliminates the first harmonic simultaneously at both drains to this order, not merely the interference current at a particular value of $\varphi$.

The neutral-free $2q$ singlet can contribute its own second harmonic, which is independent of the neutral rotations and dark at the upstream-sensitive drain 1 in the local cubic theory. Higher tunneling orders can also contribute to both harmonics.

\subsection{A rotation visible only with the loop closed}
\label{sec:loop_frames}
To see what changes when one contact of the triangle is switched off, it is useful to change the spinor bases. On edge $i$ absorb the static rotation into the neutral field so that its propagator is scalar. Fix the spinor basis at the upstream endpoint. In this representation $\Psi_{i,u}=\widetilde\Psi_{i,u}$ and $\Psi_{i,d}=U_i^\dagger\widetilde\Psi_{i,d}$, with the scalar flight-time dependence retained in the new fields. A contact $j:i\to k$ then couples $\widetilde\Psi_{k,u}^\dagger$ to $\widetilde\Psi_{i,d}$ through the matrix $G_j=\Gamma_jU_i^\dagger$. Consequently $\tau=\operatorname{Tr}(G_CG_BG_A)$. Independent changes of spinor basis by $S_i\in SU(2)$ on each edge give
\begin{align}
 G_A&\longrightarrow S_1G_AS_0^\dagger,\notag\\
 G_B&\longrightarrow S_2G_BS_1^\dagger,\notag\\
 G_C&\longrightarrow S_0G_CS_2^\dagger .
 \label{eq:loop_frames}
\end{align}
These are changes of representation, not physical changes of gate voltages or tunneling. The independent neutral input states and charge observables are invariant under these rotations, and the singlet has no neutral spinor index.

\textit{Switching off one contact of the triangle.}---Suppose contacts $A$ and $B$ are nonpolarizing, and contact $C$ is arbitrary. By definition,
\[
 \Gamma_j^\dagger\Gamma_j=|\gamma_j|^2\mathbf1,
 \qquad j=A,B.
\]
The total tunneling weight $\|\Gamma_j|w\rangle\|^2$ of any incident unit spinor $|w\rangle$ is then $|\gamma_j|^2$, independent of its polarization. Since the rotations $U_i$ are unitary, we also have $G_j^\dagger G_j=|\gamma_j|^2\mathbf1$. Hence $G_A=\gamma_A Q_A$ and $G_B=\gamma_B Q_B$, where $Q_j\in SU(2)$ and the complex $\gamma_j$ include the overall phases of the matrices. The strengths $|\gamma_A|$ and $|\gamma_B|$ need not be equal. A nonpolarizing contact can therefore change the component without favoring any incident spinor; conversion and selectivity are distinct.

With $C$ switched off, the choice
\begin{equation*}
 S_0=\mathbf1,\qquad S_1=Q_A^\dagger,\qquad
 S_2=Q_A^\dagger Q_B^\dagger
\end{equation*}
makes $G_A'=\gamma_A\mathbf1$ and $G_B'=\gamma_B\mathbf1$. Both rotations have been removed from the Hamiltonian of the device with only $A$ and $B$ active.

The remaining pairs, $AC$ and $BC$, each contain contact $C$ and one nonpolarizing contact. We first choose independent bases at the two ends of $C$ so that its matrix is diagonal. To see this, write its singular-value decomposition as
\[
 \begin{gathered}
 G_C=e^{i\chi}V_C
 \begin{pmatrix}s_1&0\\0&s_2\end{pmatrix}W_C^\dagger,\\
 V_C,W_C\in SU(2),\quad s_i\ge0.
 \end{gathered}
\]
Choosing $S_0=V_C^\dagger$ and $S_2=W_C^\dagger$ removes both spinor rotations from $G_C$, leaving its singular values and overall phase. There is still a free basis $S_1$ on edge 1. For the pair $BC$ choose $S_1=S_2Q_B$, which gives
\[
 G_B'=\gamma_B S_2 Q_B S_1^\dagger=\gamma_B\mathbf1.
\]
For $AC$ choose $S_1=S_0Q_A^\dagger$, with the analogous result for $G_A'$. Thus in either pair only the singular values of the contacts and their scalar factors remain.

The geometric Aharonov--Bohm charge phases with only two contacts active do not obstruct these basis choices. In fact, under a charge rephasing $\widetilde\Psi_i\to e^{i\chi_i}\widetilde\Psi_i$, the phase $\varphi_j$ of a directed transfer from $i$ to $k$ transforms as
\[
 \varphi_j\longrightarrow\varphi_j+\chi_k-\chi_i .
\]
The two link phases can both be removed on an open chain. Only their sum around a closed loop is invariant under rephasing. The geometric phase of a singlet transfer is twice that of a doublet transfer. Independent microscopic contact phases are not in general removable and are held fixed here.

For fixed contact singular values, microscopic scalar phases and scalar propagators, the Hamiltonians of the open chain for different choices of static rotations are therefore related by such basis changes. In the doublet-plus-singlet model with $SU(2)$-invariant incoming neutral states, this symmetry holds to all orders in tunneling. With any one contact switched off, the terminal currents can be finite, but they are unchanged by the neutral rotations. This applies to the full currents, including any local contributions at biased contacts.

\textit{Closing the loop.}---For three contacts, the successive basis changes cancel within the loop product,
\begin{align*}
 G_C'G_B'G_A'={}&S_0G_CS_2^\dagger
                   S_2G_BS_1^\dagger S_1G_AS_0^\dagger\\
             ={}&S_0(G_CG_BG_A)S_0^\dagger .
\end{align*}
Thus the trace $\tau$ is invariant under all the local basis choices in Eq.~\eqref{eq:loop_frames}. If all three contacts are nonpolarizing, the product after extracting the fixed scalar strengths and phases is an ordered $SU(2)$ rotation around the closed path (a Wilson loop). Its eigenvalues cannot be changed by choosing local bases. An analogous distinction between open paths and closed loops occurs in electron interferometers with spin--orbit coupling and the Aharonov--Casher phase \cite{Avishai2019}. For example, if this rotation is initially the identity, a relative phase gate of angle $\alpha$ gives
\begin{equation}
 \frac{\tau(\alpha)}{\tau(0)}=\cos(\alpha/2).
 \label{eq:loop_half_angle}
\end{equation}
At $\alpha=\pi$ the cubic harmonic vanishes although the currents in every configuration with only two contacts active are unchanged. In general the trace of an $SU(2)$ matrix is real; without selectivity at any contact, at fixed scalar response and contact phases the harmonic can change sign but has no isolated zero with nonzero phase winding in a two-phase scan. Replacing $U_1$ by $-U_1$ reverses the sign of $H_r^{(3)}$, shifting the fringe by $\pi$ at fixed charge phase. By contrast, $U_1\varrho_B U_1^\dagger$ in Eq.~\eqref{eq:transported_overlap} is unchanged. Absorbing the spinor sign into a redefinition of the charge phase would hide this distinction; a common charge-phase reference is essential.

\textit{Three fully polarizing contacts.}---As a different limiting case, suppose each contact selects a single spinor on each adjacent edge. The transfer matrix has rank one: it projects onto one incoming spinor, annihilates its orthogonal partner and creates a selected outgoing spinor. In contrast, a rank-two matrix connects two independent spinors with possibly unequal amplitudes. For rank-one contacts we may write
\begin{align*}
 G_A&=\gamma_A|A_1\rangle\langle A_0|,\\
 G_B&=\gamma_B|B_2\rangle\langle B_1|,\\
 G_C&=\gamma_C|C_0\rangle\langle C_2|,
\end{align*}
where $|A_i\rangle$ denotes the unit spinor selected by $A$ on edge~$i$. The choices at different contacts are independent. On edge~1, for example, $A$ creates $|A_1\rangle$ and $B$ projects onto $|B_1\rangle$, which may differ from $|A_1\rangle$. Multiplication gives
\begin{align*}
 \tau={}&\gamma_A\gamma_B\gamma_C
 \langle C_2|B_2\rangle\langle B_1|A_1\rangle
 \langle A_0|C_0\rangle .
\end{align*}
For each shared edge the squared modulus of the corresponding overlap is $(1+\kappa_{ij})/2$ [Eq.~\eqref{eq:transported_overlap}]. The three polarization overlaps and the local strengths $N_j$ from Eq.~\eqref{eq:contact_filters} therefore give
\[
 |\tau|^2=N_AN_BN_C\!\prod_{ij=AB,BC,CA}\!\frac{1+\kappa_{ij}}{2},
\]
as in Eq.~\eqref{eq:pure_loop}. They give no information about the phase of the product. For example, if all contacts project onto the $+$ component at both their endpoints, $U_0=U_2=\mathbf1$ and $U_1=Z(\alpha)$, all three overlaps remain unity, whereas $\tau(\alpha)=e^{i\alpha/2}\tau(0)$. The phase difference is observable relative to the same charge-phase reference. For general partially polarizing contacts even the modulus of $\tau$ need not be fixed by measurements with only two contacts active at a time.

\textit{Sensitivity to the order of rotations.}---The trace in Eq.~\eqref{eq:loop_half_angle} alone does not establish noncommutativity, since commuting rotations can produce it. Consider instead three rotations about orthogonal axes and contacts $\Gamma_j=\gamma_j\mathbf1$. In the direction of the positive tunneling loop, the matrices in the trace are $U_2^\dagger=X(a)$, $U_1^\dagger=Y(b)$ and $U_0^\dagger=Z(c)$, where
\begin{gather*}
 X(a)=e^{-ia\sigma_x/2},\quad Y(b)=e^{-ib\sigma_y/2},\\
 Z(c)=e^{-ic\sigma_z/2}.
\end{gather*}
These are the adjoints of the physical neutral rotations, since the tunneling loop follows the charge direction (opposite to neutral propagation). Exchanging the rotations $X$ and $Y$ changes the order in the product. In expanding the exponentials the identity $\sigma_x\sigma_y\sigma_z=i\mathbf1$ supplies a term of opposite sign in the two cases.
The two normalized traces are
\begin{align}
 \frac12\operatorname{Tr}[X(a)Y(b)Z(c)]&=c_0-s_0,\notag\\
 \frac12\operatorname{Tr}[Y(b)X(a)Z(c)]&=c_0+s_0,
 \label{eq:loop_order}
\end{align}
where $c_0=\cos(a/2)\cos(b/2)\cos(c/2)$ and $s_0=\sin(a/2)\sin(b/2)\sin(c/2)$. The trace of a product of two matrices is unchanged when their order is reversed; the fixed third rotation supplies the reference needed to distinguish orders. For $a=b=c=\pi/2$ the first trace vanishes and the second equals $1/\sqrt2$. This comparison requires changing the ordered rotations physically, not reversing the source bias. It is an electrical signature of noncommuting neutral rotations, observable only with the loop closed in this example, in a Hall state with Abelian quasiparticle exchange. The sensitivity to the order of rotations has an optical counterpart \cite{Yang2019}.
\subsection{A two-phase scan with one polarizing contact}
\label{sec:loop_gates}
A mixer on edge 1 can be placed between two independently controlled phase-shifting electrodes [Fig.~\ref{fig:loop_device}]. Each electrode changes the relative phase of the doublet without converting its components [Eq.~\eqref{eq:Zgate}], whereas coherent electron transfer between the two constituent channels of the same edge produces mixing, with probability $p=\sin^2(\vartheta/2)$ for conversion in a fixed transverse region. Following the neutral propagation from $B$ to $A$, we write
\begin{align}
 U_1=U=Z(b)R_x(\vartheta)Z(a),\qquad
 U_0=U_2=\mathbf1,\notag\\
 R_x(\vartheta)=e^{-i\vartheta\sigma_x/2}.
 \label{eq:loop_gates}
\end{align}
Fixed rotations on the other arms can be absorbed into the contact matrices. For a simple illustration choose two nonpolarizing contacts and a return contact which favors a spinor along the mixer axis,
\begin{align}
 \Gamma_A=\gamma_A\mathbf1,\qquad
 \Gamma_B=\gamma_B\mathbf1,\notag\\
 \Gamma_C=\gamma_C(\mathbf1+\lambda\sigma_x),\qquad 0<\lambda\le1 .
 \label{eq:loop_analyzer}
\end{align}
The amplitude asymmetry $\lambda$ gives contact $C$ a polarization of magnitude $2\lambda/(1+\lambda^2)$. The strengths $\gamma_j$ can differ. For any choice of two active contacts, the currents are independent of the gate phases under the conditions of Sec.~\ref{sec:loop}\,\ref{sec:loop_frames}.

The inverse rotation in Eq.~\eqref{eq:loop_trace} is
\[
 U^\dagger=\begin{pmatrix}
 c e^{i(a+b)/2}&i s e^{i(a-b)/2}\\
 i s e^{-i(a-b)/2}&c e^{-i(a+b)/2}
 \end{pmatrix},
\]
where $c=\cos(\vartheta/2)$ and $s=\sin(\vartheta/2)$. Thus the paths that preserve the component acquire half the sum of the phases, whereas conversion by the mixer produces half their difference. Writing $\gamma=\gamma_A\gamma_B\gamma_C$, we obtain the normalized trace
\begin{align}
 z(a,b)&=\frac{\tau}{2\gamma}
 =\tfrac12\operatorname{Tr}[(\mathbf1+\lambda\sigma_x)U^\dagger]\notag\\
 &=\cos(\vartheta/2)\cos[(a+b)/2]\notag\\
 &\quad+i\lambda\sin(\vartheta/2)\cos[(a-b)/2].
 \label{eq:loop_z}
\end{align}
The normalized trace has the form of a mixed-state spin interference amplitude \cite{Sjoqvist2000}, although its weight here is determined by the tunneling matrix of the return contact, not by a polarized incident state. The transverse return contact makes both alternatives observable in the complex harmonic $H_r^{(3)}=2\gamma\mathcal K_r z(a,b)$. If the mixer commuted with the phase rotations, the trace could depend only on $a+b$.

\begin{figure}[ht]
\centering
\includegraphics[width=\columnwidth]{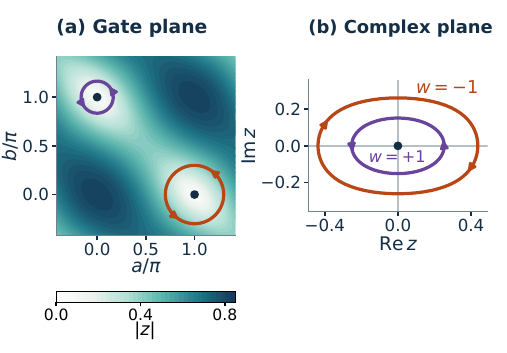}
\caption{Calculated complex trace $z$ in Eq.~\eqref{eq:loop_z} for $\vartheta=\pi/2$ and $\lambda=0.6$. Counterclockwise gate contours around $(\pi,0)$ and $(0,\pi)$ map to clockwise and counterclockwise curves in the complex plane, respectively. The phase of the cubic harmonic winds by $-2\pi$ and $+2\pi$.}
\label{fig:loop_winding}
\end{figure}

\textit{Isolated zeros and phase winding.}---For $0<\vartheta<\pi$, Eq.~\eqref{eq:loop_z} has zeros at $(a,b)=(\pi,0)$ and $(0,\pi)$. To determine their character, expand about the first zero, $a=\pi+\delta a$ and $b=\delta b$:
\begin{equation}
 z=-\tfrac12 c(\delta a+\delta b)
   -\tfrac{i\lambda}{2}s(\delta a-\delta b)
   +O(|\delta\boldsymbol\alpha|^2),
 \label{eq:loop_linear}
\end{equation}
where $\delta\boldsymbol\alpha=(\delta a,\delta b)$. The Jacobian of $(\operatorname{Re}z,\operatorname{Im}z)$ with respect to $(a,b)$ is $-\lambda\sin\vartheta/4$ at this point. At the second it has the opposite sign. The nonzero Jacobians imply isolated simple zeros of the full cubic coefficient, not merely of its linearization.

To characterize them, follow the measured complex harmonic $H_r=h_R+ih_I$ along a closed curve $\mathcal C$ of gate settings on which $H_r\ne0$. The integer
\begin{equation}
 \begin{aligned}
 w_{\mathcal C}&=\frac{1}{2\pi}\!\oint_{\mathcal C}
 \frac{h_R\,dh_I-h_I\,dh_R}{h_R^2+h_I^2}\\
 &=\frac{1}{2\pi}\!\oint_{\mathcal C}d\arg H_r .
 \end{aligned}
 \label{eq:loop_winding}
\end{equation}
counts the signed number of revolutions of $H_r$ around the origin of the complex plane. The winding is defined for any continuous, nonzero response on the contour (the integral assumes a piecewise smooth curve); the complex response need not be a holomorphic function of $a+ib$. At cubic order the harmonic is proportional to $z$. If the complex proportionality factor stays smooth and nonzero throughout the enclosed disk, it adds no winding. Hence the winding around a simple zero is the sign of the Jacobian of $z$. For the two counterclockwise contours in Fig.~\ref{fig:loop_winding}, these integers are $-1$ and $+1$: the phase of the first harmonic winds by $-2\pi$ and $+2\pi$, respectively. The fringe maximum moves in the opposite direction. The two drains have the same node positions and winding at this order.

As for phase singularities in polarization interferometry \cite{Bhandari1992,Bhandari2002}, neither the size nor the shape of a contour matters: under any continuous deformation that keeps the harmonic nonzero on every intermediate contour, the integer cannot change (Appendix~\ref{app:vortex}). Thus the experiment need not probe the zero itself. It suffices to follow the fringe phase on a suitable contour with finite signal. A common charge-phase reference must be used throughout the contour. Since $Z(a+2\pi)=-Z(a)$, we use a continuous choice of spinor and charge-phase conventions in the gate region containing the contours. This spinor sign reflects the double cover of vector rotations by $SU(2)$. The topological invariant characterized here is a winding of a complex electrical response, not a charge localized on an edge, nor an alteration of the Abelian quasiparticle exchange algebra. Its stability against physical perturbations is discussed in Sec.~V.

\subsubsection*{General contact polarizations}
Does this pair of zeros require the special contact matrices in Eq.~\eqref{eq:loop_analyzer}? Keep the rotations on arm 1 as in Eq.~\eqref{eq:loop_gates}, but otherwise allow arbitrary fixed contact matrices and rotations on the other arms. A cyclic permutation of the trace gives
\begin{align}
 \tau&=\operatorname{Tr}(P U^\dagger),\notag\\
 P&=\Gamma_A U_0^\dagger\Gamma_C U_2^\dagger\Gamma_B .
 \label{eq:loop_general_analyzer}
\end{align}
The matrix $P$ is the product of transfer amplitudes along the alternative part of the loop; it is not a density matrix. Its singular-value decomposition is
\[
 \begin{gathered}
 P=e^{i\chi}V_P
 \begin{pmatrix}s_1&0\\0&s_2\end{pmatrix}W_P^\dagger,\\
 V_P,W_P\in SU(2),
 \end{gathered}
\]
with $s_1\ge s_2\ge0$. The columns of $W_P$ and $V_P$ come from diagonalizing $P^\dagger P$ and $PP^\dagger$, respectively, whose eigenvalues are $s_1^2$ and $s_2^2$. Let $|w\rangle$ and $|v\rangle$ denote the respective unit spinors for $s_1$, so that $P|w\rangle=e^{i\chi}s_1|v\rangle$. They specify the pair of states most strongly connected by the alternative path, not a pure incident neutral state.

The rotated matrix $W_P^\dagger U^\dagger V_P$ belongs to $SU(2)$, so its two diagonal elements are complex conjugates $d$ and $d^*$, where $d=\langle Uw|v\rangle$. We obtain
\begin{align}
 e^{-i\chi}\tau&=s_1 d+s_2 d^*\notag\\
 &=(s_1+s_2)\operatorname{Re}d
    +i(s_1-s_2)\operatorname{Im}d .
 \label{eq:loop_svd_trace}
\end{align}
If both singular values are equal and nonzero, this trace is real up to a constant phase and has no isolated zeros with nonzero winding. If $P=0$ the harmonic is identically zero. For $s_1>s_2$, both coefficients in the last expression are nonzero and $\tau=0$ requires precisely $d=0$. This is true even when $s_2=0$.

We can find the required relative phases geometrically. Define the unit Bloch vectors $\mathbf r_w=\langle w|\boldsymbol\sigma|w\rangle$ and $\mathbf t=\langle v|\boldsymbol\sigma|v\rangle$, and let $\mathbf r=\mathcal R(U)\mathbf r_w$ be the vector of $U|w\rangle$. The squared overlap equals the trace of the product of their projectors,
\[
 |d|^2=\operatorname{Tr}(|v\rangle\langle v|U|w\rangle\langle w|U^\dagger).
\]
Writing the projectors in terms of their Bloch vectors and using $\operatorname{Tr}\sigma_i=0$ and $\operatorname{Tr}(\sigma_i\sigma_j)=2\delta_{ij}$ gives
\[
 |d|^2=\operatorname{Tr}\left(
 \frac{\mathbf1+\mathbf t\cdot\boldsymbol\sigma}{2}
 \frac{\mathbf1+\mathbf r\cdot\boldsymbol\sigma}{2}\right)
 =\frac{1+\mathbf t\cdot\mathbf r}{2}.
\]
Thus the trace vanishes when the two vectors point in opposite directions, $\mathbf r=-\mathbf t$.

Let $n=(\mathbf r_w)_z$ and $m=t_z$, and denote the azimuth of $\mathbf r_w$ by $\phi_w$. The first phase rotation $Z(a)$ advances this azimuth by $a$. The transverse rotation $R_x(\vartheta)$ then gives the $z$ component
\begin{align*}
 k(a)=n\cos\vartheta
  +\sqrt{1-n^2}\sin\vartheta\sin(a+\phi_w).
\end{align*}
Varying $a$ therefore sweeps the latitude between
\begin{equation}
 n\cos\vartheta\ \pm\sqrt{1-n^2}\,|\sin\vartheta|.
 \label{eq:loop_z_range}
\end{equation}
The final phase rotation $Z(b)$ changes the azimuth without affecting this latitude. The first step in reaching $-\mathbf t$ is therefore to choose $a$ such that $k(a)=-m$. The second step is to fix the azimuth with $b$. For two distinct crossings of the latitude $-m$ as $a$ varies over $2\pi$, we need
\[
 |m+n\cos\vartheta|<\sqrt{1-n^2}\,|\sin\vartheta|.
\]
Squaring and collecting terms gives the criterion
\begin{equation}
 m^2+n^2+2mn\cos\vartheta<\sin^2\vartheta .
 \label{eq:loop_node_criterion}
\end{equation}
For unequal singular values and independent full phase ranges, this strict inequality gives two isolated simple zeros per $2\pi\times2\pi$ phase cell. At each crossing $b$ sets the required azimuth. The two crossings have opposite slopes $k'(a)$, and their winding numbers have opposite signs, as shown in Appendix~\ref{app:vortex}. Equality can give a tangency or a degenerate set of zeros; the reverse strict inequality excludes zeros of the trace.

For a balanced mixer, $\vartheta=\pi/2$, Eq.~\eqref{eq:loop_node_criterion} becomes $m^2+n^2<1$. The allowed directions occupy a finite range. Even weak conversion suffices for suitable coherent superpositions: if the two singular spinors have the same population $w_+$ of the $+$ component, then $m=n=2w_+-1$. For $s_1>s_2$ and $0<\vartheta<\pi$, the criterion becomes
\[
 |2w_+-1|<\sqrt p,\qquad p=\sin^2(\vartheta/2).
\]
For example, even a conversion probability of one percent allows $0.45<w_+<0.55$. More generally, weak mixing requires approximately compensating longitudinal projections, $m\simeq-n$, with nonzero transverse components.

For three fully polarizing contacts with nonzero return overlaps on arms 0 and 2, the selected spinors on arm 1 determine the node condition. If both select bare species, $|d|$ equals either $|\cos(\vartheta/2)|$ (same species) or $|\sin(\vartheta/2)|$ (opposite species) and is independent of $a,b$. In contrast, selecting the superposition $(|+\rangle+|-\rangle)/\sqrt2$ at both ends gives $m=n=0$, permitting any partial conversion. A diagonal $P=\operatorname{diag}(s_1,s_2)$ with $s_1>s_2$ likewise has $|\tau|\ge(s_1-s_2)\cos(\vartheta/2)>0$ for $0<\vartheta<\pi$. Without conversion at all, $U=Z(a+b)$, and this scan cannot produce isolated winding zeros.

The accessible range can be increased if the mixer strength is adjustable: choosing $\cos\vartheta=-mn$ satisfies Eq.~\eqref{eq:loop_node_criterion} for all $|m|,|n|<1$. Simple zeros can thus occur even if a phase scan with $C$ switched off modulates the detector current. The zeros are harder to resolve for weak conversion or nearly equal singular values of $P$. In the latter case one quadrature of the harmonic is small [Eq.~\eqref{eq:loop_svd_trace}].

\subsection{Symmetry of the harmonics at a node}
\label{sec:loop_parity}
With nonpolarizing contacts $A$ and $B$, write $G_A=\gamma_A Q_A$ and $G_B=\gamma_B Q_B$, where $Q_A,Q_B\in SU(2)$. The frame transformation of Sec.~\ref{sec:loop}\,\ref{sec:loop_frames} makes these two matrices scalar and leaves
\begin{equation}
 M=G_C Q_B Q_A,\qquad
 \tau=\gamma_A\gamma_B\operatorname{Tr}M
 \label{eq:loop_remaining_matrix}
\end{equation}
on contact $C$. Place the scalar loop phase on this link, $e^{i\varphi}$ for a doublet transfer and $e^{2i\varphi}$ for the singlet. At a node $\operatorname{Tr}M=0$ we have $M=(\mathbf x+i\mathbf y)\cdot\boldsymbol\sigma$ with real vectors $\mathbf x,\mathbf y$. A rotation $S=i\hat{\mathbf n}\cdot\boldsymbol\sigma$ about a direction perpendicular to both sends $M$ to $-M$ by conjugation. The same rotation on all three edges leaves the scalar links and the preparation invariant, while a shift $\varphi\to\varphi+\pi$ supplies the compensating sign. The singlet is invariant under $S$ and $e^{2i(\varphi+\pi)}=e^{2i\varphi}$.

For the restricted static doublet-plus-singlet Hamiltonian, the rotation therefore relates the full Hamiltonian and the corresponding electrical current operators at the two phases. This proves
\begin{equation}
 I_r(\varphi+\pi)=I_r(\varphi)
 \label{eq:loop_parity}
\end{equation}
at the trace node. All odd harmonics vanish to every order. The even harmonics are allowed and can contain both direct singlet transfers and higher-order processes. Other transfer operators with independent contact matrices, such as electron tunneling of charge $3q$, a polarized neutral input or imperfect charge-neutral separation may break the symmetry. This is a phase selection rule within the specified open device, with no universal change of the magnetic period.

\section{Robustness of the phase defects}
\label{sec:robustness}

\textit{Finite flight times.}---The two drain currents involve different combinations of tunneling histories. Every history contributing to the same cubic harmonic carries the same spinor factor $\tau$ [Eq.~\eqref{eq:loop_trace}], which can be taken outside the time integrals. For separated modes and static rotations, Eq.~\eqref{eq:loop_harmonic} therefore gives a relation between the two complex harmonics throughout the scan,
\[
 H_1^{(3)}(a,b)=C_{12}H_2^{(3)}(a,b),\qquad
 C_{12}=\frac{\mathcal K_1}{\mathcal K_2}.
\]
We assume that both $\mathcal K_r$ are nonzero and stay fixed as $a$ and $b$ are varied. Wherever both fringes are visible, their amplitude ratio and relative phase are constant. Their zeros coincide and the winding around each isolated zero is the same at both drains. The flight times can be arbitrary.

The value $|C_{12}|=2$ follows in the short-flight limit [Eq.~\eqref{eq:loop_scalar}]. The approach to this limit can be slow. For example, for three identical arms with equal charge and neutral flight times, $x=1$ and $\zeta=0.01$ [Eq.~\eqref{eq:scales_pair}], the full cubic response gives $|C_{12}|\simeq2.27$~\cite{directional}. Long flight times, particularly those of the slow neutral mode, can strongly suppress the fringe at finite temperature without moving its zeros. Mode separation also suppresses Mach--Zehnder interference at $\nu=2/3$~\cite{GoldsteinGefen2016} and $\nu=2$~\cite{lev_dephasing}. These trace zeros differ from the suppression of selected harmonics by thermal averaging of statistical phases in the quantum-dot geometry of Ref.~\cite{park_dephasing}. The symmetry in Eq.~\eqref{eq:loop_parity}, under its stated conditions, also holds at finite flight times.

\textit{Phase fluctuations.}---Consider slowly fluctuating classical gate phases, with fixed contact matrices and scalar responses. The observed harmonic is the average of the complex coefficient, not of its magnitude. An independent fluctuation $\delta\varphi$ of the loop phase simply multiplies this average by $\langle e^{i\delta\varphi}\rangle$, preserving the zeros if this factor is nonzero. For fluctuations $\delta a,\delta b$ of the neutral phases in Eq.~\eqref{eq:loop_gates}, let
\begin{equation}
 d_\pm=\big\langle e^{i(\delta a\pm\delta b)/2}\big\rangle .
 \label{eq:robust_noise_factors}
\end{equation}
The diagonal and off-diagonal elements of $U^\dagger$ acquire the factors $d_+$ and $d_-$, respectively, or their conjugates. Their average can hence be written as $\langle U^\dagger\rangle=D U_{\rm eff}^\dagger$, with
\begin{align}
 D^2&=c^2|d_+|^2+s^2|d_-|^2,\notag\\
 \tan\frac{\vartheta_{\rm eff}}2&=\tan\frac\vartheta2\frac{|d_-|}{|d_+|}.
 \label{eq:robust_effective_rotation}
\end{align}
Here $c=\cos(\vartheta/2)$, $s=\sin(\vartheta/2)$, and $U_{\rm eff}$ has the form \eqref{eq:loop_gates} with phases $a_{\rm eff}=a+\arg d_++\arg d_-$ and $b_{\rm eff}=b+\arg d_+-\arg d_-$, and angle $\vartheta_{\rm eff}$. For a fixed noise distribution and nonzero factors, the averaged harmonic thus obeys the criterion \eqref{eq:loop_node_criterion} with $\vartheta_{\rm eff}$. Independent gate fluctuations have $|d_-|=|d_+|$ and only attenuate the fringe and shift its phase coordinates. In contrast, centered Gaussian phase noise with covariance $C_{ab}=\langle\delta a\,\delta b\rangle$ gives $|d_-|/|d_+|=e^{C_{ab}/2}$. For suitable contact polarizations this change of mixing angle can bring the two opposite-index zeros together and remove them. For the transverse analyzer of Fig.~\ref{fig:loop_winding}, both zeros remain at their original positions for finite centered Gaussian fluctuations, although the fringe may become unobservably small.

\textit{Imperfect separation of modes.}---The residual coupling $u$ in Eq.~\eqref{eq:H0} breaks the neutral $SU(2)$ symmetry. Even on a uniform edge it changes the exponents of the two quasiparticle correlations differently [Eq.~\eqref{eq:splitting}]. The common trace factor is thus no longer enforced. On homogeneous edges at fixed scaled bias and flight parameters, the perturbation requires $|\beta|\ln(E_{\rm UV}/k_{\rm B}T)\ll1$, in addition to Eq.~\eqref{eq:residual}. Here $E_{\rm UV}$ is an ultraviolet energy scale. Small bare $u$ alone does not suffice as $T$ tends to zero.

For a smooth, sufficiently small perturbation of the complex harmonic at finite temperature, a simple zero moves by
\begin{equation}
 \binom{\delta a_r}{\delta b_r}=
 -J_r^{-1}\binom{\operatorname{Re}\delta H_r}{\operatorname{Im}\delta H_r}
 \label{eq:robust_displacement}
\end{equation}
to first order, where $J_r=\partial(\operatorname{Re}H_{r,0},\operatorname{Im}H_{r,0})/\partial(a,b)$ and $\delta H_r$ are evaluated at the unperturbed zero of $H_{r,0}$. The corrections need not be the same at both drains, so weak residual mixing can split coincident zeros even though each winding survives. For example, the cubic net injected currents have different node shifts when only an outer arm has weak residual coupling. If the leads also have imperfect mode separation, the relation between injection and measured current must account for upstream charge collection. More generally, the winding \eqref{eq:loop_winding} on a contour $\mathcal C$ remains unchanged whenever
\begin{equation}
 \max_{\mathcal C}|\delta H_r|<\min_{\mathcal C}|H_{r,0}|,
 \label{eq:robust_contour}
\end{equation}
since continuously adding the perturbation cannot produce a zero on the contour. This criterion also applies to higher tunneling orders. Reduced visibility shrinks this margin of stability, even when attenuation alone leaves the zeros intact. Hence a useful experimental test of robustness is the winding of each drain harmonic separately, rather than exact coincidence of the two minima.

\section{Experimental realization and signatures}
\label{sec:experiment}

Where do the two components of the doublet mix? Mixing on an edge and conversion at a QPC can give the same dependence of the fringe on the gate phases. We can probe either process by choosing what lies between the two gates.

In all the devices considered here, each reservoir prepares the incoming modes of its edge. We assume weak backscattering throughout. A constriction that redirects the inner channel to another reservoir would require different boundary conditions.

For illustration, take $v_c=2\times10^5$~m/s and $v_n=3\times10^4$~m/s. The charge and neutral modes traverse a $1\,\mu\mathrm m$ arm in $5$ and $33$~ps, respectively. For three such arms at $T=10$~mK and $V=15\,\mu\mathrm V$, we evaluate the cubic response using the full propagators of Ref.~\cite{directional}. The fringe amplitudes at drains 1 and 2 are about $71\%$ and $60\%$ of their respective short-flight values [Eq.~\eqref{eq:loop_scalar}]. Doubling the arm length reduces these fractions to $56\%$ and $52\%$. In the weak tunneling regime, halving both $T$ and $V$ then restores the original fractions.

\subsection{Mixing on a single edge}
\label{sec:exp_edge}
In Fig.~\ref{fig:loop_device}, both phase electrodes and the mixer act on edge~1. The electrodes couple differently to its two constituent channels [Eq.~\eqref{eq:Zgate}]. Coherent electron transfer between the channels mixes the doublet.

Suppose only the $-$ component tunnels at all three contacts. Can the fringe still have isolated zeros? Take $\Gamma_j=\gamma_j|-\rangle\langle-|$ and $U_0=U_2=\mathbf1$. The loop then measures a single amplitude, $\tau/\gamma=\langle-|U_1^\dagger|-\rangle$, with $\gamma=\gamma_A\gamma_B\gamma_C$. For the sequence shown, this amplitude is $\cos(\vartheta/2)e^{-i(a+b)/2}$. Both gates change only its phase.

Now add two fixed rotations outside the gates. The neutral mode travels from $B$ to $A$. Before reaching gate $a$, it encounters a mixer $W$ that prepares an equal superposition. A second mixer $W^\dagger$ recombines the amplitudes after gate $b$. With $W|-\rangle=(|+\rangle+|-\rangle)/\sqrt2$ we obtain
\[
 \begin{aligned}
 U_1&=W^\dagger Z(b)R_x(\vartheta)Z(a)W,\\
 \tau/\gamma&=\cos(\vartheta/2)\cos[(a+b)/2]\\
 &\quad+i\sin(\vartheta/2)\cos[(a-b)/2].
 \end{aligned}
\]
This is the function $z(a,b)$ in Eq.~\eqref{eq:loop_z} at $\lambda=1$, with two simple zeros for $0<\vartheta<\pi$.

The two additional mixers also affect the current measured with $C$ switched off. To see this, recall that the normalized amplitude for the closed loop satisfies $|\tau/\gamma|^2=(1+\kappa_{AB})/2$ in this example [Eq.~\eqref{eq:pure_loop}]. Thus the overlap of the two contact polarizations varies with the gate phases. The detector current follows this variation whenever the two responses in Eq.~\eqref{eq:readout} differ.

Why is the overlap constant without the two extra mixers? For the sequence $Z(b)R_x(\vartheta)Z(a)$ at fixed $\vartheta$, it suffices that each contact on edge~1 favor one of the components $+$ or $-$, so that $\boldsymbol\eta_j=h_j\hat{\mathbf z}$ for $j=A,B$ [Sec.~\ref{sec:directional}\,\ref{sec:two_order}]. Both gates rotate about the $z$ axis. The first leaves $\boldsymbol\eta_B$ unchanged, and the second preserves the projection onto $\boldsymbol\eta_A$. Thus $\kappa_{AB}=h_Ah_B\cos\vartheta$ and the fourth-order detector current is independent of $a$ and $b$.

If the tunneling matrices $\Gamma_A$ and $\Gamma_B$ are diagonal in the gate basis, this independence holds to all orders in the doublet-plus-singlet model. Each contact then preserves the label but can still favor one component if its two diagonal entries have different magnitudes. Since each matrix commutes with $Z$, the phase rotation next to it can be moved through the contact and absorbed into the choice of basis on the outer edge [Eq.~\eqref{eq:loop_frames}]. This argument applies to the effective matrices after including any fixed rotations between the gates and the contacts. The rotations $W$ and $W^\dagger$ make the effective matrices nondiagonal even though only the $-$ component tunnels at each QPC.

\subsection{Conversion at a quantum point contact}
\label{sec:exp_qpc}
\begin{figure}[ht]
\centering
\includegraphics[width=\columnwidth]{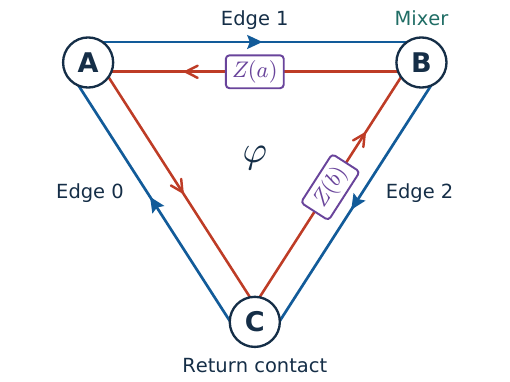}
\caption{The gates on edges~1 and~2 set the relative phases $a$ and $b$, respectively. If there is no mixing on the edge segments between the gates and $B$, a change of component between the gates must occur at $B$. Blue arrows show the direction of charge propagation and the positive orientation of the amplitude loop. Red arrows show the direction of neutral propagation. All three edges connect to reservoirs as in Fig.~\ref{fig:loop_device}.}
\label{fig:distributed_geometry}
\end{figure}

We now place the gates on different edges with $B$ between them [Fig.~\ref{fig:distributed_geometry}]. The sign of the phase at each gate depends on the component. Comparing the two signs can reveal conversion during tunneling even if the fringe never vanishes. We take $U_1=Z(a)$ and $U_2=Z(b)$, with $U_0$ fixed.

A cyclic permutation in Eq.~\eqref{eq:loop_trace} gives
\begin{align}
 \tau&=\operatorname{Tr}[\mathcal P_B Z^\dagger(b)
                          \Gamma_B Z^\dagger(a)],\notag\\
 \mathcal P_B&=\Gamma_A U_0^\dagger\Gamma_C .
 \label{eq:distributed_trace}
\end{align}
Here $\mathcal P_B$ describes the return path from edge~2 to edge~1 via $C$ and $A$. Denote the components before and after tunneling at $B$ by $i$ and $j$. With $s_+=1$ and $s_-=-1$, we obtain
\begin{equation}
 \tau=\sum_{i,j=\pm}(\mathcal P_B)_{ij}(\Gamma_B)_{ji}
                  e^{i(s_i a+s_j b)/2}.
 \label{eq:distributed_components}
\end{equation}

When the quasiparticle retains its label, the two phases enter with the same sign. Conversion reverses one sign. Once the common charge phase is accounted for (Sec.~\ref{sec:experiment}\,\ref{sec:exp_measure}), a Fourier component of $H_r^{(3)}$ at $(a-b)/2$ reveals conversion between the gates. Isolated zeros require both sum and difference terms.

A null result is inconclusive. Even when $B$ converts one component into the other, the matching return amplitude in Eq.~\eqref{eq:distributed_components} may vanish. Determining $\Gamma_B$ itself generally requires calibration of the return amplitudes and the scalar response. Since fixed rotations between the gates and $B$ enter the effective $\Gamma_B$, attributing conversion to the QPC also requires independent control of mixing along these short segments.

The motion of the fringe can reveal a pair of zeros without probing either zero directly. After correcting for the common charge phase, let $H=H_r^{(3)}$. Wherever $H\ne0$, the first harmonic peaks at $\varphi_{\max}=-\arg H$. Grouping the terms in Eq.~\eqref{eq:distributed_components} by the component at the second gate gives
\[
 \begin{gathered}
 H=A_+(a)e^{ib/2}+A_-(a)e^{-ib/2},\\
 2|H|^2\,\partial_b\varphi_{\max}=|A_-|^2-|A_+|^2 .
 \end{gathered}
\]
At fixed $a$, the larger amplitude determines which way the maximum moves as $b$ increases. The difference of squared amplitudes is a constant plus a sinusoid in $a$. If the direction reverses as we vary $a$, the magnitudes cross twice per period. At each crossing a unique $b$ modulo $2\pi$ gives complete cancellation. The two simple zeros have opposite windings.

\textit{Conversion probability.}---Take $U_0=\mathbf1$, with $A$ nonpolarizing and $C$ selective as in Eq.~\eqref{eq:loop_analyzer}. Let $B$ rotate the spinor during tunneling, $\Gamma_B=\gamma_B R_x^\dagger(\vartheta)$. For an incident $+$ quasiparticle we obtain
\[
 \Gamma_B|+\rangle=\gamma_B\big[
  \cos(\vartheta/2)|+\rangle+i\sin(\vartheta/2)|-\rangle\big].
\]
Contact $B$ is nonpolarizing because $\Gamma_B^\dagger\Gamma_B=|\gamma_B|^2\mathbf1$. Every normalized incident spinor has the same total tunneling weight $|\gamma_B|^2$. Given that a $+$ quasiparticle has tunneled, the probability of finding it in the $-$ component is $p_B=\sin^2(\vartheta/2)$. The same probability applies to the reverse change of label.

Can measurements with one contact of the triangle switched off reveal this conversion, as they did for the mixers $W$ and $W^\dagger$? Compare
\[
 \Gamma_B=\gamma_B\mathbf1\quad\text{or}\quad
 \Gamma_B=\gamma_B R_x^\dagger(\pi/2).
\]
The two choices give $p_B=0$ and $p_B=1/2$, respectively, however weak the tunneling. In both cases $A$ and $B$ are nonpolarizing. With any one QPC switched off, the currents are independent of $a$ and $b$ and identical for the two choices at fixed scalar parameters [Sec.~\ref{sec:loop}\,\ref{sec:loop_frames}]. Closing the loop reveals a term depending on $(a-b)/2$ only in the second case.

For arbitrary $\vartheta$ we again find $\tau/(2\gamma)=z(a,b)$ [Eq.~\eqref{eq:loop_z}]. This suggests a way to measure $p_B$ using only fringe amplitudes.

At $a=b=\pi/2$ only the conversion term survives. Reversing the sign of $b$ isolates the term that preserves the component. For $0\le\vartheta<\pi$ the ratio of the two first-harmonic amplitudes at the same drain is, to leading order,
\[
 r_B=\frac{|H_r(\pi/2,\pi/2)|}{|H_r(\pi/2,-\pi/2)|}
     =\lambda\tan(\vartheta/2).
\]
If the selectivity $\lambda>0$ of $C$ is known, we obtain $p_B=r_B^2/(\lambda^2+r_B^2)$. The common charge phase can differ between the two measurements without affecting this ratio. Unequal attenuation of the two terms by phase noise requires a correction (Sec.~\ref{sec:robustness}).

\textit{Choice of geometry.}---If the aim is to observe isolated zeros, the preferred gate arrangement depends on which superpositions the contacts select. Suppose each QPC projects onto one incident spinor and creates one outgoing spinor. Even on the same edge, $|A_1\rangle$ and $|B_1\rangle$ may differ [Sec.~\ref{sec:loop}\,\ref{sec:loop_frames}]. Each matrix has rank one, a property unchanged by fixed rotations on either side. In Fig.~\ref{fig:distributed_geometry}, both $\Gamma_B$ and the return matrix $\mathcal P_B$ then have rank at most one. Each phase enters a separate spinor overlap, so Eq.~\eqref{eq:distributed_trace} reduces to a product $f(a)g(b)$. Any zero then extends along a line. With both gates on edge~1, the two phases enter the same overlap and isolated zeros are possible, as in the example with $W$.

At the other extreme, if all three contacts are nonpolarizing, a neutral rotation can suppress the fringe but cannot give an isolated zero with nonzero winding [Sec.~\ref{sec:loop}\,\ref{sec:loop_frames}]. A single selective contact can suffice, as $C$ does in Eq.~\eqref{eq:loop_analyzer}. Weak conversion can then produce winding, although resolving the smaller quadrature near a minimum becomes more difficult.

\subsection{A two-contact Fabry--P\'erot interferometer}
\label{sec:exp_fp}
\begin{figure}[ht]
\centering
\includegraphics[width=\columnwidth]{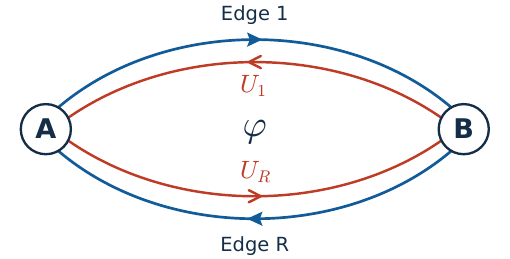}
\caption{Two weak QPCs connect the same two open edges. Charge propagates from $A$ to $B$ on edge~1 and back from $B$ to $A$ on $R$ (blue). The neutral rotations $U_1$ and $U_R$ follow the red arrows. The two tunneling paths acquire a relative Aharonov--Bohm phase $\varphi$. Leads to the two reservoirs are omitted.}
\label{fig:fp}
\end{figure}

The return path in Fig.~\ref{fig:distributed_geometry} can be simplified. Join edges~2 and~0 in Fig.~\ref{fig:intro_geometries}(a) directly to form one coherent edge $R$ (Fig.~\ref{fig:fp}). A quasiparticle can now tunnel from $R$ to edge~1 at either $A$ or $B$. The two amplitudes interfere already in second order~\cite{Smits2014}. We take $V_R=V$, $V_1=0$ and absorb the statistical phase of a fixed enclosed charge into $\varphi$.

With $0$ and $2$ both replaced by $R$ in Eq.~\eqref{eq:two_transfers}, the two transfers into edge~1 are $T_A$ and $T_B^\dagger$. In Fig.~\ref{fig:intro_geometries}(a) the product $T_B T_A$ transfers charge from edge~0 to edge~2 and has zero expectation value. Here $\langle T_B(t)T_A(0)\rangle_0$ contains one creation and one annihilation field on each edge. Contracting their spinor indices as in Eq.~\eqref{eq:loop_trace} gives
\begin{equation}
 \tau_{\rm FP}=\operatorname{Tr}
 \big(\Gamma_B U_1^\dagger\Gamma_A U_R^\dagger\big).
 \label{eq:fp_trace}
\end{equation}

\begingroup\clubpenalty=10000
\textit{Relation to the single-contact current.}---The scalar part is the product of two edge correlators~\cite{lev_dephasing,Levkivskyi2009,Smits2014}. The local currents add on edge~1. For unresolved flight times the doublet current $I_1^{(2)}=-I_R^{(2)}$ follows from Eq.~\eqref{eq:local_strength} for a single QPC at bias $V$ by replacing
\[
 N_j\ \longrightarrow\ N_A+N_B+
 2\operatorname{Re}\big(e^{i\varphi}\tau_{\rm FP}\big).
\]
Thus even for weak tunneling the fringe can be comparable to the background if the two contacts have similar strengths.\par
\endgroup

Finite flight times leave the local terms unchanged and replace $\tau_{\rm FP}$ by $\mathcal M(V)\tau_{\rm FP}$. For unequal arms this can shift the phase as well as reduce the amplitude. The four mode correlators in the cross term have signed delays and exponents
\[
\begin{aligned}
 d&=(t_{1c},-t_{1n},-t_{Rc},t_{Rn}),\\
 p&=(1/6,1/2,1/6,1/2),
\end{aligned}
\]
where $t_{jc}$ and $t_{jn}$ are the positive charge and neutral flight times on edge $j$. A mode traveling from $A$ to $B$ enters with a positive delay. Shifting the integration contour by $-i\hbar/(2k_{\rm B}T)$ turns the thermal correlators into powers of $g(t)=1/\cosh(\pi k_{\rm B}Tt/\hbar)$. The cross term and local terms transfer the same charge, so the detailed-balance factor cancels in their ratio. We obtain
\begin{equation}
 \mathcal M(V)=
 \frac{\int dt\,e^{iqVt/\hbar}\prod_k g(t-d_k)^{p_k}}
      {\int dt\,e^{iqVt/\hbar}g(t)^{4/3}} .
 \label{eq:fp_scalar}
\end{equation}
At $V=0$ the current vanishes and both integrals are strictly positive. Thus even for unequal flight times, the first harmonic of the linear conductance vanishes precisely at the zeros of $\tau_{\rm FP}$ to this order. For two $1\,\mu\mathrm m$ arms with the parameters given at the start of this section, $\mathcal M(0)\simeq0.995$ and $\mathcal M(15\,\mu\mathrm V)\simeq0.984$.

The conductance fringe without injection serves as a reference in Ref.~\cite{HanLeeSim2024}. Here we vary the fringe itself by rotating the doublet. Goldstein and Gefen~\cite{GoldsteinGefen2016} noted that one can absorb a disorder-induced rotation into the amplitudes at one QPC.

With $U_1=Z(a)$ and $U_R=Z(b)$, Eq.~\eqref{eq:distributed_trace} now has $\mathcal P_B=\Gamma_A$. Choosing $\Gamma_A=\gamma_A(\mathbf1+\lambda\sigma_x)$ with $0<\lambda\le1$ and $\Gamma_B=\gamma_B R_x^\dagger(\vartheta)$ with $0<\vartheta<\pi$ gives $\tau_{\rm FP}/(2\gamma_A\gamma_B)=z(a,b)$ of Eq.~\eqref{eq:loop_z}, with both windings of Fig.~\ref{fig:loop_winding}.

\textit{Reversing the winding.}---Keep the same $\Gamma_A$ and set $\Gamma_B=\gamma_B\mathbf1$. On edge~1 place gate $a$ between two fixed mixers, so that $Y(a)=WZ(a)W^\dagger$ with $W=R_x(-\pi/2)$. This gives a rotation about the $y$ axis. Use two electrodes in turn to apply the same phase $b$, first on $R$, then on edge~1 between the last mixer and $A$. The two settings give
\[
 (U_1,U_R)=\big(Y(a),Z(b)\big)
 \quad\text{or}\quad
 \big(Z(b)Y(a),\mathbf1\big).
\]
Cyclically moving $\Gamma_A$ to the front of the trace leaves $Z^\dagger Y^\dagger$ in the first setting and $Y^\dagger Z^\dagger$ in the second. Since $\sigma_y\sigma_z=i\sigma_x$, the normalized traces are
\begin{equation}
 \frac{\tau_{\rm FP}^{(\pm)}}{2\gamma_A\gamma_B}
 =\cos\frac a2\cos\frac b2
 \ \pm i\lambda\sin\frac a2\sin\frac b2 ,
 \label{eq:fp_order}
\end{equation}
respectively. If the rotations commuted, the two traces would agree. Here the normalized traces are complex conjugates. For a fixed nonzero scalar response the fringe magnitudes agree throughout the scan, but the windings around $(\pi,0)$ and $(0,\pi)$ change from $(-1,+1)$ to $(+1,-1)$. We use counterclockwise contours and the same signs of $a$, $b$ and $\varphi$ in both scans.

\subsection{Measuring the currents and the fringe}
\label{sec:exp_measure}
The two calibrated phases must be independently tunable. We keep contact matrices and scalar responses fixed during each scan.

First measure the current at each QPC separately. Its $e/3$ contribution gives the total tunneling strength of the doublet [Eq.~\eqref{eq:local_strength}]. Recent interference measurements at particle--hole-conjugate fillings illustrate the importance of distinguishing the $e/3$ contribution from those of larger charges~\cite{Ghosh2025,Kim2026}.

Safi and Sukhorukov~\cite{SafiSukhorukov2010} proposed determining the tunneling charge $q$ from the photo-assisted current. Under a periodic drive of frequency $f$, the time-averaged current samples the nonlinear dc characteristic at voltages $V+nhf/q$ with integer $n$. Even for a linear dc characteristic, the same voltage scale can be resolved in photo-assisted shot noise~\cite{Safi2022}. De \textit{et al.}~\cite{De2025} used this noise measurement to identify $e/3$ tunneling at $\nu=2/3$.

In the Fabry--P\'erot geometry the neutral-free $2e/3$ singlet can give a more visible fringe than the doublet when the neutral mode is slow~\cite{RosenowStern2020}. Separate the first harmonic by scanning $\varphi$ at each gate setting. The excess currents on the two edges are equal and opposite. Switching off either QPC leaves only a local current. The triangle also allows us to measure the directional response and to compare two independent drain signals.

\textit{Directional detection.}---Switch off $C$ and ground edge~1. Bias edge~0 and measure at~2, then bias edge~2 and measure at~0, grounding the detector in each case [Eq.~\eqref{eq:two_currents}]. Repeat both measurements while scanning $a$ and $b$. For each of the other two choices of active contacts, ground their common edge and again interchange the source and detector~\cite{directional}.

Restore all three contacts and set $(V_0,V_1,V_2)=(V,0,0)$. At each setting of $a$ and $b$, scan the loop phase $\varphi$ independently and record both drain currents using a stable common phase reference. The coefficients of $\cos\varphi$ and $\sin\varphi$ are $2\operatorname{Re}H_r$ and $-2\operatorname{Im}H_r$, respectively.

The gates couple to the charge density [Eq.~\eqref{eq:gate_decomp}] and may also change the enclosed flux. Both effects shift the phase of the two components equally. If the leading $2q$ singlet contribution dominates the second harmonic at drain~2, tracking its phase provides a check. This phase changes by twice the common shift and is insensitive to neutral rotations [Sec.~\ref{sec:loop}\,\ref{sec:loop_complex}].

Where the cubic response dominates, we can correct for the common shift and separate the terms in Eq.~\eqref{eq:distributed_components} by two scans of $H_r(a,b)$ in Fig.~\ref{fig:distributed_geometry}. Equal and opposite increments of $a$ and $b$ keep $a+b$ fixed, so only the conversion terms vary. Equal increments keep $a-b$ fixed, so only the terms that preserve the component vary.

\textit{Comparing the drains.}---In the same cubic regime, fit the complex constant $C_{12}$ of Sec.~\ref{sec:robustness} where both fringes are well resolved. Use it to predict the amplitude and phase at drain~1 from those at drain~2. Elsewhere in the scan, test whether
\[
 H_1(a,b)-C_{12}H_2(a,b)
\]
is consistent with zero. This avoids dividing by a small amplitude near a zero. The fit absorbs a fixed relative gain, but testing $|C_{12}|=2$ in the short-flight limit requires calibrated gains. Higher orders in tunneling or changes in flight times can affect the comparison.

\textit{Phase winding.}---In either interferometer, follow the first harmonic along a closed contour of gate voltages enclosing a single minimum. The harmonic must remain visible throughout. A common phase shift that is smooth and single-valued over the enclosed region leaves the zeros and their windings unchanged. A net shift of one period gives a unit winding [Eq.~\eqref{eq:loop_winding}]. As $\arg H_r$ increases, the maximum of the first harmonic moves toward smaller $\varphi$. This requires a continuous phase reference but no tuning to the exact zero. In the triangle each winding can survive even if a weak perturbation separates the two minima [Sec.~\ref{sec:robustness}].

Varying a QPC voltage between complete scans can reveal how the zeros move as the conversion amplitudes change. Other coherent paths can also produce winding, and proportional drain harmonics alone do not identify the microscopic mechanism. Interchanging the order of rotations and repeating the measurements with one contact switched off provide additional tests.

\section{Conclusions}
\label{sec:conclusions}

We have investigated the electrical signatures of coherent transformations of the charge-$e/3$ quasiparticle doublet at filling $\nu=2/3$. In all three geometries the uncoupled edges are in equilibrium with their respective reservoirs. The bias shifts the energies of both components equally and leaves the incident neutral modes in thermal equilibrium. In the directional measurement with separated charge and neutral modes, an excitation produced at one weak quantum point contact modifies the tunneling rates at a second contact. The downstream and upstream detector currents depend on the overlap of the contact polarizations after neutral propagation. This provides a means of detecting phase accumulation and mixing of the doublet during propagation, as well as the order of these operations. In particular, we have found that the sign of the upstream current can be reversed without reversing the source bias. This overlap, however, cannot distinguish the rotation matrices $U$ and $-U$.

Adding a third contact changes the nature of the measurement. For separated modes and static neutral rotations, the leading interference harmonic is cubic in the tunneling amplitudes and proportional to the trace of an ordered product of contact and neutral rotation matrices. In the model retaining the $e/3$ doublet and the neutral-free $2e/3$ singlet, if two contacts have the same total tunneling weight for every incident doublet superposition, neutral rotations leave the currents with any one of the three contacts switched off unchanged, at fixed contact weights, scalar phases and propagation correlators. With all three contacts active, the interference fringe is still sensitive to the neutral rotations and, in particular, to the order of noncommuting rotations.

With two independent phase controls, the complex interference harmonic can have isolated zeros carrying opposite winding numbers. We have established the conditions on the contact selectivity and mixing for their appearance. For separated modes and static rotations, the two complex cubic harmonics are proportional throughout the gate scan if both response coefficients are fixed and nonzero. The zeros and their winding numbers therefore coincide at the two drains for arbitrary flight times. The magnitude of the proportionality factor approaches two in the short-flight limit. Weak perturbations may displace the zeros and, in particular, separate the nodes of the two drain harmonics, but their individual winding numbers are preserved under sufficiently small changes of the harmonic on an enclosing contour. In the restricted model of doublet and singlet tunneling, when two contacts have polarization-independent tunneling weights, a symmetry at a node suppresses all odd harmonics, not just the leading one.

Connecting the two outer edges directly gives a two-contact Fabry--P\'erot interferometer. The fringe is then quadratic in the tunneling amplitudes, like the local current. At this order the first harmonic of the linear conductance retains the zeros of the spinor trace for arbitrary finite flight times. We have given an example in which interchanging two rotations reverses the windings at both zeros without changing the fringe magnitude. The two terminal currents carry only one independent interference signal.

With suitable mixers, phase electrodes on a single edge probe coherent electron transfer between its constituent channels even if only one component tunnels at each contact. With the electrodes on different edges, a term at the difference phase in the complex harmonic reveals conversion between the electrodes once the common charge phase is accounted for. The signal requires a matching amplitude on the return path. The currents with one or two contacts active provide complementary tests to measurements of the amplitude and position of the three-contact interference fringe. In particular, following the fringe along a closed contour of gate voltages provides a direct measurement of its winding without having to tune the device to a point of vanishing interference. Together with comparisons of different rotation orders, such measurements would reveal coherent neutral dynamics within an Abelian quantum Hall state, without invoking non-Abelian quasiparticle exchange statistics.

\section*{ACKNOWLEDGMENTS}

During preparation of this work, OpenAI \mbox{ChatGPT} (GPT-6.2 Sol) was used to assist with algebraic cross-checks, numerical verification, and manuscript revision.

\appendix
\renewcommand{\thesection}{\Alph{section}}
\makeatletter
\renewcommand{\@seccntformat}[1]{Appendix~\csname the#1\endcsname.\hspace{.55em}}
\makeatother
\numberwithin{equation}{section}
\renewcommand{\theequation}{\thesection\arabic{equation}}
\section{Mixing of the edge modes}
\label{app:mixing}

We calculate the dimensions of the local operators on a uniform segment of the clean edge, before adding electron transfer. The interaction is screened and the velocities in Eq.~\eqref{eq:H0} are taken to be independent of momentum over the energy range of interest.

The equal-time commutators in the constituent basis have the form
\begin{equation}
 [\partial_x\phi_i(x),\phi_j(y)]
 =2\pi i(K^{-1})_{ij}\delta(x-y)
 \label{eq:bare_algebra}
\end{equation}
with $K=\operatorname{diag}(1,-3)$. Equation~\eqref{eq:charge_neutral} brings the commutator matrix to $\Sigma=\operatorname{diag}(1,-1)$. The opposite signs reflect the opposite directions of propagation. To diagonalize the Hamiltonian while preserving these commutators, we set
\begin{align}
 \binom{\phi_c}{\phi_n}
 &= B(\lambda)\binom{\varphi_d}{\varphi_u},\notag\\
 B(\lambda)&=
 \begin{pmatrix}
 \cosh\lambda & \sinh\lambda\\
 \sinh\lambda & \cosh\lambda
 \end{pmatrix}.
 \label{eq:boost}
\end{align}
Indeed, $B^T\Sigma B=\Sigma$. The off-diagonal element of the transformed velocity matrix vanishes when
\begin{equation}
 u\cosh 2\lambda+\tfrac12(v_c+v_n)\sinh 2\lambda=0.
 \label{eq:cancel}
\end{equation}
Thus $\tanh 2\lambda=\beta$ with the sign in Eq.~\eqref{eq:residual}. The fields $\varphi_d$ and $\varphi_u$ propagate downstream and upstream, respectively.

For a vertex $:\!\exp[i(a\phi_c+b\phi_n)]\!:$ the coefficients in the eigenmode basis are
\begin{align}
 a_d&=a\cosh\lambda+b\sinh\lambda,\notag\\
 b_u&=b\cosh\lambda+a\sinh\lambda .
 \label{eq:boost_coefficients}
\end{align}
The two independent modes contribute the powers $a_d^2$ and $b_u^2$ to the local two-point function. Their difference $a^2-b^2$ is invariant, whereas their sum determines the single-edge scaling dimension,
\begin{equation}
 2h=a_d^2+b_u^2
 =\frac{a^2+b^2+2\beta ab}{\sqrt{1-\beta^2}} .
 \label{eq:h_general}
\end{equation}
The interference term $2\beta ab$ changes sign between the two charge-$e/3$ vertices. Substituting $a=1/\sqrt6$ and $b=\pm1/\sqrt2$ gives
\begin{equation}
 h_\pm=\frac{1}{\sqrt{1-\beta^2}}
 \left(\frac13\pm\frac{\beta}{2\sqrt3}\right).
 \label{eq:h_exact}
\end{equation}
For the singlet and the electron-transfer operator one of the two coefficients vanishes. Their dimensions,
\begin{equation}
 h_s=\frac{1}{3\sqrt{1-\beta^2}},\qquad
 h_{J^\pm}=\frac{1}{\sqrt{1-\beta^2}},
 \label{eq:h_other}
\end{equation}
change only in second order.

At a weak point contact between two independent identical edges, transfer from component $\sigma$ to $\sigma'$ involves one field on each edge. The dimensions therefore add,
\begin{align}
 \Delta_{\sigma\sigma'}&=h_\sigma+h_{\sigma'},\notag\\
 \Delta_{++}-\Delta_{--}&=\frac{2\beta}{\sqrt{3(1-\beta^2)}} .
 \label{eq:qpcsplit}
\end{align}
For example, if $\beta>0$ and both processes are present, transfer in the $-$ component grows relative to transfer in the $+$ component as the energy scale is lowered in the weak-tunneling regime. For a transfer that changes the component, the linear corrections at the two ends cancel.

These powers apply when the local correlations probe a homogeneous edge. A short region with $u\ne0$ embedded between separated leads requires matching the propagating modes at its ends. The homogeneous exponents alone do not determine the interference signal in that geometry.

\section{Neutral pseudospin and its rotation}
\label{app:spin}

We give the normalization of the pseudospin density and derive Eq.~\eqref{eq:spinor_transport}. Write $V_b=:\!\exp(ib\phi_n)\!:$, with equal short-distance normalization for the two fields $g_\pm\propto V_{\pm1/\sqrt2}$. From Eqs.~\eqref{eq:bare_algebra} and \eqref{eq:jz},
\begin{align}
 [J^z(x),\phi_n(y)]&=\frac{i}{\sqrt2}\delta(x-y),\notag\\
 [J^z(x),g_\pm(y)]&=\mp\tfrac12\delta(x-y)g_\pm(y).
 \label{eq:long_action}
\end{align}
The minus sign for $g_+$ reflects our use of annihilation fields.

For the transverse components we specify the relative exchange signs explicitly. On the neutral vertex lattice let $F$ act as $(-1)^m$ in the sector with $2S^z=m$, where $S^a=\int dx\,J^a$. Thus $F$ anticommutes with $V_{\pm1/\sqrt2}$ and commutes with $V_{\pm\sqrt2}$. One local convention is
\begin{align}
 g_-^\dagger&=V_{1/\sqrt2},\qquad
 g_+^\dagger=F V_{-1/\sqrt2},\notag\\
 J^+&=\frac{F}{2\pi a_0}V_{-\sqrt2},\qquad
 J^-=(J^+)^\dagger .
 \label{eq:cocycle}
\end{align}
Here $a_0$ is a short-distance cutoff. $F$ records the parity of the vertex label and introduces no additional dynamical variable. This choice concerns a single edge.

Use the coordinate $s$ along neutral propagation. At short separation $r=s-s'$ the contraction of $V_a(s)$ and $V_b(s')$ gives $[(\epsilon-ir)/a_0]^{ab}$, with $\epsilon\to0^+$. For $J^+g_-^\dagger$ the power is $-1$ and the remaining vertex is $g_+^\dagger$. Reversing the order changes $r$ to $-r$ and moves $F$ through $g_-^\dagger$, giving a minus sign. The singular part of the commutator is therefore
\begin{align}
 [J^+(s),g_-^\dagger(s')]&=
 \lim_{\epsilon\to0^+}\frac{\epsilon}{\pi(\epsilon^2+r^2)}
 g_+^\dagger(s')\notag\\
 &=\delta(r)g_+^\dagger(s').
 \label{eq:raising}
\end{align}
The product with $g_+^\dagger$ is regular and the commutator vanishes. The lowering operation follows in the same way. This fixes the unit transition matrix element. A different relative phase of the two fields changes the phase assigned to $\xi$ consistently.

Taking adjoints gives the local action on the annihilation spinor,
\begin{equation}
 [J^a(x),g(y)]=-\delta(x-y)\frac{\sigma_a}{2}g(y),
 \label{eq:current_spinor}
\end{equation}
where $\sigma_a$ are Pauli matrices. The density $J^a$ has units of inverse length and $\xi$ has units of energy. In a free segment its flux along $x$ is $-v_nJ^a$.

Using $\rho_1=3\rho/2+eJ^z$ and $\rho_2=-\rho/2-eJ^z$ we obtain
\begin{equation}
 H_g=\int dx\,\left[\frac{3\mathcal E_1-\mathcal E_2}{2e}\rho
 +\delta\mathcal E\,J^z\right].
 \label{eq:gate_decomp}
\end{equation}
Only the second term acts on $g$. Inserting Eq.~\eqref{eq:current_spinor} into $[g,H_g+H_\perp]$ gives $Mg$ in Eq.~\eqref{eq:spinor_transport}. Over a mixer of length $\ell$ define $g_{\rm out}(t)=R g_{\rm in}(t-\ell/v_n)$. For a fixed transverse axis, $N=M/|\xi|$ is constant wherever $\xi\ne0$ and $N^2=\mathbf1$. Hence $R=\mathbf1\cos(\vartheta/2)-iN\sin(\vartheta/2)$.

Finally, the free neutral Hamiltonian commutes with the global pseudospin generators since all three densities propagate chirally. A thermal input with no pseudospin bias and no sector selection breaking this symmetry is invariant under $SU(2)$. An electric bias couples to the total charge, which commutes with these generators. Rotations about $z$ eliminate the off-diagonal correlators and a half-turn about $x$ interchanges the diagonal entries. Thus
\begin{equation}
 \langle g_B(t)g_B^\dagger(0)\rangle=G_n(t)\mathbf1 .
 \label{eq:input}
\end{equation}
Stationarity alone would not imply this identity. Substitution of $g_A(t)=U g_B(t-L/v_n)$ yields Eq.~\eqref{eq:endpoint_U}. Exchanging endpoints gives $U^\dagger$ with the corresponding scalar factors.

\section{Gate-induced changes of the two currents}
\label{app:directional}

At fixed contact strengths, Eq.~\eqref{eq:four} follows from an identity between the same- and opposite-component response functions. We prove it in the limit $\zeta\to0$ at fixed $x$, taken after assembling the causal fourth-order current for distinct contacts. In the notation of Ref.~\cite{directional}, where $\mathcal I_r^{s,o}$ are denoted by $R_r^{s,o}$, Eqs.~(B13)--(B16) give
\begin{align}
 \mathcal D &\equiv
 \mathcal I_u^s-\mathcal I_u^o
 -4(\mathcal I_d^s-\mathcal I_d^o), \notag\\
 \frac{\mathcal D}{12\sqrt3\,\pi^{-1/3}}
 &=D_-^{b_s}+D_-^{b_o}
 -\sum_{\sigma=\pm}(N_\sigma^{b_s}-N_\sigma^{b_o}),
 \label{eq:directional_subtraction}
\end{align}
where $b_s=2/3$ and $b_o=-1/3$ are the mutual products of the mode coefficients. The local transfer dimension is $2/3$ in both cases.

The integrals $D$ and $N$ correspond to different time orderings of the two tunneling pairs. Let $u,v,w$ be the three positive time gaps, in units of $\hbar/(\pi k_{\rm B}T)$, and write $S_y=|\sinh y|$,
\[
 \begin{gathered}
 X=S_uS_w,\qquad Y=S_{u+v+w}S_v,\\
 Z=S_{u+v}S_{v+w}=X+Y.
 \end{gathered}
\]
With $f(s)=\sin(xs/\pi)$ and $\int_+\equiv\int_0^\infty du\,dv\,dw$, Eqs.~(B1) and (B2) of Ref.~\cite{directional} read
\begin{align*}
 D_\sigma^b&=\int_+ f(v+w)Z^{-4/3}(Y/X)^{\sigma b},\\
 N_\sigma^b&=\int_+ f(v)Y^{-4/3}(Z/X)^{\sigma b}.
\end{align*}
In the combinations in Eq.~\eqref{eq:directional_subtraction}, the identity $Z=X+Y$ yields
\begin{align*}
 D_-^{b_s}+D_-^{b_o}
 &=\int_+\frac{f(v+w)}{(XYZ)^{1/3}Y^{1/3}},\\
 \sum_\sigma(N_\sigma^{b_s}-N_\sigma^{b_o})
 &=\int_+\frac{f(v)(X^{-1/3}-Z^{-1/3})}{(XYZ)^{1/3}}.
\end{align*}

\textit{Common time separation.}---We combine the two terms at fixed time separation $s$ of the injector events. In the $D$ term take $s=v+w$, $t=s+u$, $z=w$, and in the $N$ term take $s=v$, $t=s+u$, $z=-w$. Both changes of variables have unit Jacobian in magnitude. Introduce
\begin{equation}
 F_s(t,z)=\frac{(S_{t-s}S_zS_{t-z}S_s)^{-1/3}}
 {(S_tS_{s-z})^{2/3}}.
 \label{eq:directional_integrand}
\end{equation}
The two terms become integrals of $f(s)F_s(t,z)$ over $t>s$, $0<z<s$, and of $f(s)[F_s(z,t)-F_s(t,z)]$ over $t>s$, $z<0$, respectively. Exchanging $t,z$ in the integral of $F_s(z,t)$ then gives
\begin{align}
 \frac{\mathcal D}{12\sqrt3\,\pi^{-1/3}}
 &=\int_0^\infty ds\,f(s)J(s), \notag\\
 J(s)&=\int_{t>s,\,z<s}dt\,dz\,F_s(t,z)\notag\\
 &\quad-\int_{t<0,\,z>s}dt\,dz\,F_s(t,z).
 \label{eq:directional_domain}
\end{align}

\textit{Two contour shifts.}---The transformation $(t,z)\mapsto(s-z,s-t)$ preserves $F_s$ and maps the first domain in Eq.~\eqref{eq:directional_domain} to $t>0$, $z<0$. To relate the two domains, consider
\[
 Q(y)=\prod_j[\sinh(y-a_j)]^{-\lambda_j},
 \qquad \sum_j\lambda_j=4/3,
\]
with distinct real $a_j$ and $0<\lambda_j<1$. Each hyperbolic sine has positive imaginary part in $0<\operatorname{Im}y<\pi$, which fixes the analytic branch with argument in $(0,\pi)$. The two horizontal boundary integrals of $Q$ are equal by contour deformation. The vertical segments at infinity vanish and the branch singularities at the boundaries are integrable. On the lower and upper boundaries the phases are $e^{-i\pi \Lambda(y)}$ and $e^{-i\pi(4/3-\Lambda(y))}$, respectively, where $\Lambda(y)=\sum_{a_j>y}\lambda_j$ for real $y$. Subtracting the integrals gives
\begin{equation}
 \int_{\mathbb R}dy\,
 \frac{\sin[\pi(2/3-\Lambda(y))]}
 {\prod_j S_{y-a_j}^{\lambda_j}}=0 .
 \label{eq:directional_contour}
\end{equation}
For fixed $z<0$, the $t$ dependence of $F_s$ has singularities at $(z,0,s)$ with powers $(1,2,1)/3$. The sine in Eq.~\eqref{eq:directional_contour} is $-\sqrt3/2$ for $t<0$ and $+\sqrt3/2$ for $t>0$. Consequently the first domain can be replaced by $t<0$, $z<0$. For fixed $t<0$, the $z$ dependence has singularities at $(t,0,s)$ with powers $(1,1,2)/3$. The sine equals $-\sqrt3/2$ for $z<0$, vanishes for $0<z<s$, and equals $+\sqrt3/2$ for $z>s$. This maps the integral to the second domain, $t<0$, $z>s$.

Thus $J(s)=0$ for every $s>0$, before the voltage phase is integrated. The singularities in the domain integrals are integrable, including simultaneous approach to an endpoint, with total degree at most $4/3$ in two variables. The time-gap integrals with their voltage sine converge as in Ref.~\cite{directional}. It follows that $\mathcal D=0$ for arbitrary fixed $x$ in the short-flight limit, proving Eq.~\eqref{eq:four}.

\section{Cubic loop and collected current}
\label{app:loop}
We derive the first charge-$q$ harmonic in Eq.~\eqref{eq:loop_harmonic}, extending the scalar calculation of Ref.~\cite{threepath} to coherent doublet transfer. All edge indices are cyclic. Denote the positive transfer from $j$ to $j+1$ by $T_j$ ($j=0,1,2$ for $A,B,C$), and the upstream and downstream ends of edge $j$ by $u,d$. In the voltage-phase representation,
\begin{equation}
 T_j(t)=e^{-i\varepsilon_jt/\hbar}\mathcal T_j(t),\qquad
 \varepsilon_j=q(V_j-V_{j+1}),
 \label{eq:loop_transfer}
\end{equation}
where $\mathcal T_j=\Psi_{j+1,u}^\dagger\Gamma_j\Psi_{j,d}$. We factor out the controlled phase $e^{i\varphi}$ of the positive product of three transfers. The reverse product has phase $e^{-i\varphi}$.

\textit{Exchange convention.}---For coherent mixing, both doublet components must have compatible exchange signs. Use the single-edge creation label $v=(N,k)$, where $N$ is the charge in units of $q$ and $k$ is the outer-channel charge in units of $e$. The corresponding inner-channel charge is $e(N/3-k)$. The doublet has $N=1$ and $k=1,0$, and an annihilation reverses both signs. The edge algebra assigns the bilinear form
\begin{equation}
 B(v,w)=-NN'/3+Nk'+kN'-2kk',
\end{equation}
with $w=(N',k')$. In an ordered product the bare exchange factor is $e^{-i\pi\lambda B(v,w)}$ for ordering sign $\lambda=\pm1$.

Include the vertex lattice cocycle (exchange phase) in the shift $L_v|w\rangle=\epsilon(v,w)|v+w\rangle$, choosing
\begin{equation}
 \epsilon(v,w)=\exp[i\pi(kN'-Nk')/2].
 \label{eq:loop_cocycle}
\end{equation}
It is bilinear, so the shifts are associative, and $L_vL_{-v}=1$. The exchange ratio $\epsilon(v,w)/\epsilon(w,v)$ cancels the integer sign in the bare exchange, leaving $e^{i\pi\lambda NN'/3}$. Thus the exchange angle of the whole dressed doublet is $\theta=-\pi/3$. A neutral electron transfer ($N=0$) is local with respect to the doublet.

This convention is compatible with Eq.~\eqref{eq:cocycle}. Indeed, $2S^z=2k-N$ on the relative vertex lattice, so its parity operator is $(-1)^N$. Dressing shifts by this parity for odd $k$ gives the cocycle $(-1)^{kN'}$, up to single-vertex phases. Its ratio to Eq.~\eqref{eq:loop_cocycle} is the coboundary $f(v)f(w)/f(v+w)$ with $f(v)=e^{-i\pi Nk/2}$. The two conventions are related by rephasing the vertices and lattice basis. The tunneling matrices and neutral generators are transformed consistently. The shift cocycle is used only once.

For distinct edges use the fixed ordering
$0u<0d<1u<1d<2u<2d$.
Equivalently, attach the charge string
\begin{equation}
 \exp[-i\theta N\sum_{l<r}\hat N_l]
\end{equation}
to a shift by $N$ on edge $r$, with $\hat N_l$ counting charge in units of $q$. These strings keep track of charge transfers in the ordered products. Acting from right to left, the initial charges cancel for a closed sequence. The product $\mathcal T_j\mathcal T_{j-1}\mathcal T_{j+1}$ has string phase $1$, whereas $\mathcal T_j\mathcal T_{j+1}\mathcal T_{j-1}$ has phase $e^{i\theta}$. The convention supplies the ordinary-product phase of the positive loop, without introducing a separate dynamical sector.

\textit{Spinor contraction.}---Every cubic loop inserts one creation and one annihilation field on each edge. Write $\Psi_{r,x}=W_{r,x}\psi_{r,x}$, where $W_{r,x}$ is the static neutral rotation relative to the free neutral input. Thus $U_r=W_{r,u}W_{r,d}^\dagger$. In the free frame the two-point tensors are proportional to the identity. In either ordering of the pair $\Psi_{r,d,i}$, $\Psi_{r,u,k}^\dagger$, its tensor becomes $(U_r^\dagger)_{ik}$ multiplying the corresponding scalar correlator. The dressed exchange phases above depend only on the charge. Consequently every positive word has the same spinor contraction
\begin{equation}
 \tau=\operatorname{Tr}(\Gamma_C U_2^\dagger\Gamma_B
                U_1^\dagger\Gamma_A U_0^\dagger).
 \label{eq:loop_trace_app}
\end{equation}
Here the contractions go from the upstream to the downstream ends, opposite to propagation of the neutral mode. Reversing the winding conjugates the full coefficient, including the response phases. Diagonal contacts and $U_r=\mathbf1$ give the sum of the two diagonal loop products.

For rank-one contacts the trace is a product of three spinor overlaps, one on each edge. Its modulus obeys
\begin{equation}
 \frac{|\tau|^2}{\prod_j\operatorname{Tr}(\Gamma_j^\dagger\Gamma_j)}
 =\prod_{ij=AB,BC,CA}\frac{1+\kappa_{ij}}2,
 \label{eq:pure_loop}
\end{equation}
where $\kappa_{ij}$ is the polarization overlap of contacts $i$ and $j$ [Eq.~\eqref{eq:transported_overlap}]. For rank-one matrices the three local strengths and the three overlaps determine $|\tau|$. For general matrices the same information can be insufficient.

\textit{Terminal expansion.}---The measured excess current into reservoir $r$ equals the charge injected into that edge by its two contacts. The current operator and its cubic contribution are
\begin{align}
 \hat I_r&=\frac{iq}{\hbar}
   [T_r-T_r^\dagger-T_{r-1}+T_{r-1}^\dagger],\notag\\
 I_r^{(3)}&=-\frac1{\hbar^2}\int_{t_2<t_1<0}dt_1dt_2\,\notag\\
 &\qquad\times\big\langle [[\hat I_r(0),H_T(t_1)],H_T(t_2)]\big\rangle_0 .
 \label{eq:loop_nested}
\end{align}
The signs implement charge injection, so the sum over the three terminals vanishes identically. The nested commutator includes all orderings of the two earlier transfers and their adjoint windings. Charge neutrality on each edge requires equal transferred charge on each link in a cubic loop. The $2q$ singlet contributes its own harmonic.

Let $u=-t_1$, $v=t_1-t_2$ be positive time gaps, and denote the two chronologies with latest link $j$ by
$(j,j-1,j+1)$ (downstream) and $(j,j+1,j-1)$ (upstream).
Extract $\tau$, the loop phase and the voltage factors. For the separated modes, in the unresolved-flight limit each scalar vertex pair has exponent $\Delta=\delta_c+\delta_n=2/3$, with $\delta_c=1/6$ and $\delta_n=1/2$. Define the positive thermal envelopes
\begin{align*}
 W&=g(u)g(v)g(u+v),\\
 g(t)&=\left[\frac{\pi k_{\rm B}T\tau_0/\hbar}
                  {\sinh(\pi k_{\rm B}Tt/\hbar)}\right]^\Delta.
\end{align*}
The four words of a nested commutator have signs $(+,-,-,+)$. Their phases relative to $W$, for the ordered operators $X,Y,Z$ at $0,-u,-u-v$, are shown in the table.
\begin{center}
\begin{tabular}{c|cc}
 word & downstream & upstream\\ \hline
 $XYZ$ & $e^{-3i\pi\Delta/2}$ & $e^{i\theta}e^{-3i\pi\Delta/2}$\\
 $YXZ$ & $e^{i\theta}e^{-i\pi\Delta/2}$ & $e^{-i\pi\Delta/2}$\\
 $ZXY$ & $e^{i\pi\Delta/2}$ & $e^{i\theta}e^{i\pi\Delta/2}$\\
 $ZYX$ & $e^{i\theta}e^{3i\pi\Delta/2}$ & $e^{3i\pi\Delta/2}$
\end{tabular}
\end{center}
Each ordinary pair contributes $e^{-i\pi\Delta\,\mathrm{sgn}(t_{\rm left}-t_{\rm right})/2}$, and the remaining factors are the charge-string phases. The sum of the words, denoted by $M_d$ or $M_u$, yields
\begin{align}
 M_d &= e^{-3i\pi\Delta/2}W
       (1-e^{2\pi i\delta_c})(1-e^{2\pi i\Delta}),\notag\\
 M_u &= e^{i\theta}e^{-3i\pi\Delta/2}W
       (1-e^{2\pi i\delta_n})(1-e^{2\pi i\Delta}).
 \label{eq:loop_word_factors}
\end{align}
These are the scalar directional factors of Ref.~\cite{threepath}, since $\theta=\pi(\delta_c-\delta_n)$. In particular, $-iM_d=\mathcal A_dW$, $-iM_u=\mathcal A_u W$, where
$\mathcal A_d=(-i/\sqrt3)\mathcal A$, $\mathcal A_u=(-2i/\sqrt3)\mathcal A$ and $\mathcal A=3i e^{i\pi/3}$.

For the downstream chronology the voltage factor is
$e^{-i\varepsilon_j u/\hbar+i\varepsilon_{j+1}v/\hbar}$, and for the upstream one it is $e^{-i\varepsilon_j u/\hbar+i\varepsilon_{j-1}v/\hbar}$. Following Eq.~\eqref{eq:loop_nested}, the terminal bracket is the difference between the factors for $j=r$ and $j=r-1$ in each chronology. This gives the following brackets at equal drains, with drops $(E,0,-E)$ and $E=q(V_0-V_1)>0$:
\begin{align*}
 B_{2d}&=D,\qquad B_{1u}=-D^*,\\
 B_{1d}&=e^{-iEv/\hbar}-e^{-iEu/\hbar},\\
 B_{2u}&=e^{iEu/\hbar}-e^{iEv/\hbar},\\
 D(u,v)&=e^{iE(u+v)/\hbar}-e^{-iEv/\hbar}.
\end{align*}
The terms $B_{1d}$ and $B_{2u}$ are antisymmetric in $u,v$ and integrate to zero. Define
\begin{equation}
 F=\mathcal A\int_0^\infty du\,dv\,W D .
 \label{eq:loop_F}
\end{equation}
The positive Fourier coefficient in Eq.~\eqref{eq:loop_harmonic} is the integral of $-iM_d B_{rd}-iM_u B_{ru}$ times $q\tau/\hbar^3$. Using $-\mathcal A/\mathcal A^*=e^{2\pi i/3}$ gives
\begin{align}
 H_2^{(3)}&=\frac{-iq}{\sqrt3\hbar^3}F\tau,\notag\\
 H_1^{(3)}&=\frac{-2iq}{\sqrt3\hbar^3}e^{2\pi i/3}F^*\tau,\notag\\
 H_0^{(3)}&=-H_1^{(3)}-H_2^{(3)} .
 \label{eq:loop_coeff_app}
\end{align}
These coefficients vanish at equilibrium. The dimension of $F$ is time squared, and that of $\tau$ is energy cubed. Thus each coefficient has units of current. For the singlet $\delta_n=0$, giving a zero upstream factor by Eq.~\eqref{eq:loop_word_factors} and hence a dark drain 1 at this order in the local separated model.

\textit{Convergence and nonzero reference.}---The short-flight reduction requires weak tunneling and $\max(2\pi k_{\rm B}T,E)t_{\rm flight}\ll\hbar$ for all participating modes on each edge. The relevant tunneling amplitude at the unbiased contact must remain weak at the thermal scale. One first evaluates the exchanges for spatially separated contacts and forms the terminal differences, then lets flight delays become unresolved as in Ref.~\cite{threepath}. In particular, with $s=u+v$, $r'=v/s$, the unsubtracted small-$s$ measure is proportional to $ds/s$ at $\Delta=2/3$. The difference $D=O(s)$ makes the radial integral finite. The angular endpoints have integrable powers $[r'(1-r')]^{-2/3}$.

Neither drain loses its scalar reference at finite temperature and positive bias. Indeed, the imaginary part of $D$ is
$\sin(Es/\hbar)+\sin(Er's/\hbar)$.
At fixed $0<r'<1$ the weight $sW$ is proportional to $1/s$ times positive decreasing factors of the form $(x/\sinh x)^{2/3}$, where $x$ is a positive multiple of $s$. Pairing successive half-periods of each sine gives a strictly positive integral. The endpoint behavior established above ensures convergence. Hence $F\ne0$. Equation~\eqref{eq:loop_coeff_app} then gives $|H_1^{(3)}|=2|H_2^{(3)}|$ whenever $\tau\ne0$. This ratio is specific to unresolved flight times. With finite delays the scalar integrals change, while the contraction in Eq.~\eqref{eq:loop_trace_app} survives static neutral transport.

\section{Winding at a loop zero}
\label{app:vortex}
We seek zeros of $H_r^{(3)}=\mathcal K_r\tau$ with
$\mathcal K_r\ne0$, varying only the two gates on arm~1.

The basis changes of Eq.~\eqref{eq:loop_frames} cancel on
the intermediate edges,
\begin{align}
 G'_C G'_B G'_A
 &= S_0 G_C S_2^\dagger S_2 G_B S_1^\dagger
    S_1 G_A S_0^\dagger \notag\\
 &= S_0(G_C G_B G_A)S_0^\dagger .
 \label{eq:E_cycle}
\end{align}
Thus the trace is invariant. Cyclic permutation in
Eq.~\eqref{eq:loop_trace} gives, for $U=U_1$,
\[
 \tau=\operatorname{Tr}(P U^\dagger),\qquad
 P=\Gamma_A U_0^\dagger\Gamma_C U_2^\dagger\Gamma_B .
\]
Like $U$, the return amplitude $P$ maps spinors from $B$ to
$A$ on arm~1. The endpoint bases are independent.

\textit{Singular spinors.}---Diagonalize $P^\dagger P$ in an
orthonormal basis $|\widetilde w_i\rangle$ with eigenvalues
$s_i^2=\|P|\widetilde w_i\rangle\|^2$, $s_1\ge s_2\ge0$.
For $s_i>0$ the vectors
$|\widetilde v_i\rangle=P|\widetilde w_i\rangle/s_i$ are
orthonormal eigenvectors of $PP^\dagger$ with the same
eigenvalues. Complete the left basis by orthogonality if
$s_2=0$. The two unitary basis matrices are
$\widetilde V=e^{i\chi_v}V_P$ and $\widetilde W=e^{i\chi_w}W_P$,
where each phase is half the argument of the corresponding
determinant. Thus $\chi=\chi_v-\chi_w$ in
\begin{equation}
 P=e^{i\chi} V_P
 \begin{pmatrix}s_1&0\\0&s_2\end{pmatrix} W_P^\dagger ,
 \qquad V_P,W_P\in SU(2).
 \label{eq:E_svd}
\end{equation}
The first columns $|w\rangle$ of $W_P$ and $|v\rangle$ of
$V_P$ describe a channel of $P$ even for unpolarized inputs.
The diagonal elements of $W_P^\dagger U^\dagger V_P\in SU(2)$
are $d=\langle w|U^\dagger|v\rangle$ and $d^*$. Hence
\begin{align}
 e^{-i\chi}\tau
 &=s_1d+s_2d^* \notag\\
 &=(s_1+s_2)\operatorname{Re}d
    +i(s_1-s_2)\operatorname{Im}d .
 \label{eq:E_d}
\end{align}
For $s_1>s_2$ the two terms have unequal magnitudes unless
$d=0$. A node thus requires $U|w\rangle\perp|v\rangle$, even
for $s_2=0$. For $s_1=s_2>0$ the trace lies on a fixed line
in the complex plane and cannot wind. For $P=0$ it vanishes
identically.

\textit{Access to the node.}---Denote the Bloch vectors of
$|w\rangle$, $U|w\rangle$ and $|v\rangle$ by $\mathbf r_w$,
$\mathbf r$ and $\mathbf t$. Their spinor projectors give
\begin{align}
 |d|^2
 &=\tfrac14\operatorname{Tr}\big[
 (\mathbf1+\mathbf r\cdot\boldsymbol\sigma)
 (\mathbf1+\mathbf t\cdot\boldsymbol\sigma)\big]\notag\\
 &=\tfrac12(1+\mathbf r\cdot\mathbf t).
 \label{eq:E_projectors}
\end{align}
Thus the gates must bring $\mathbf r$ to $-\mathbf t$.
Write $n=(\mathbf r_w)_z$, $m=t_z$ and denote the azimuth
of $\mathbf r_w$ by $\phi_w$. For
$U=Z(b)R_x(\vartheta)Z(a)$ the first gate advances this
azimuth by $a$. The mixer rotates the resulting $y$ and $z$
components, giving
\begin{equation}
 k(a)\equiv r_z=n\cos\vartheta+
 \sqrt{1-n^2}\sin\vartheta\sin(a+\phi_w).
 \label{eq:E_latitude}
\end{equation}
The last gate changes only the azimuth. Two distinct
crossings of $k(a)=-m$ per $2\pi$ require
\begin{equation}
 |m+n\cos\vartheta|<\sqrt{1-n^2}\,|\sin\vartheta|.
 \label{eq:E_condition}
\end{equation}
Squaring cancels the term $n^2\cos^2\vartheta$ on the two
sides, giving $m^2+n^2+2mn\cos\vartheta<\sin^2\vartheta$.
This also suffices for full scans. It excludes the poles,
so at each crossing a unique $b$ modulo $2\pi$ aligns the
azimuth with that of $-\mathbf t$. Equality gives a tangency
or a curve of zeros. The reverse strict inequality excludes
nodes for $s_1>s_2$.

\textit{Sign of the winding.}---Write $|u\rangle=U|w\rangle$,
so $d=\langle u|v\rangle$ and $k=\langle u|\sigma_z|u\rangle$.
Since $\partial_b|u\rangle=-i\sigma_z|u\rangle/2$,
\begin{align}
 J_d&=\operatorname{Im}[(\partial_a d)^*\partial_b d]\notag\\
 &=\tfrac12\operatorname{Re}
 \langle u|\sigma_z|v\rangle\langle v|\partial_a u\rangle .
 \label{eq:E_orientation}
\end{align}
At a node $|v\rangle\langle v|=\mathbf1-|u\rangle\langle u|$.
Normalization gives $\operatorname{Re}\langle u|\partial_a u\rangle=0$,
so $J_d=\frac12\operatorname{Re}\langle u|\sigma_z|\partial_a u\rangle
=k'(a)/4$. Rescaling the quadratures in Eq.~\eqref{eq:E_d} gives
\begin{equation}
 J_\tau=\tfrac14(s_1^2-s_2^2)\,k'(a),\qquad
 J_{H_r^{(3)}}=|\mathcal K_r|^2 J_\tau .
 \label{eq:E_jacobian}
\end{equation}
The two slopes are opposite, with
$|k'|^2=\sin^2\vartheta-m^2-n^2-2mn\cos\vartheta>0$.
For Eq.~\eqref{eq:loop_z} one has $m=n=0$,
$s_{1,2}=|\gamma|(1\pm\lambda)$ and $k=\sin\vartheta\sin a$.
Division by $|2\gamma|^2$ gives $J_z=-\lambda\sin\vartheta/4$
at $(\pi,0)$ and the opposite sign at $(0,\pi)$.

For $H_r=x+iy\ne0$ on a counterclockwise contour $\mathcal C$
the measured winding is
\begin{equation}
 w_{\mathcal C}=\frac1{2\pi}\oint_{\mathcal C}
                \frac{x\,dy-y\,dx}{x^2+y^2}.
 \label{eq:E_winding}
\end{equation}
With a continuous phase reference, $H_r/|H_r|$ maps
$\mathcal C$ to the unit circle. Its integer winding is
continuous, hence constant, under deformations avoiding
zeros. Near a simple zero the linear term on a small circle
traces an ellipse enclosing the origin. Higher powers of
the displacements deform it without crossing the origin,
so $w_{\mathcal C}=\operatorname{sgn} J_{H_r}$. Splitting the
contour into loops around the enclosed zeros adds their
indices. Crossing one simple node changes the winding by
$\pm1$, and enclosing both gives zero. No holomorphic dependence
on $a+ib$ is required. A smooth scalar factor
nonzero on the enclosed disk has zero winding. Follow
both angles continuously since $Z(a+2\pi)=-Z(a)$.
The winding characterizes the electrical response in gate
space. Quasiparticle exchange remains Abelian. Exact
suppression of all odd harmonics uses the additional
symmetry of Sec.~\ref{sec:loop}\,\ref{sec:loop_parity}.

\end{document}